\documentclass[aps,prd,twocolumn,superscriptaddress,nofootinbib,floatfix]{revtex4-2}
\usepackage{amsmath,amssymb,graphicx,booktabs,bm}
\usepackage[colorlinks=true,allcolors=blue]{hyperref}
\newcommand{\CnB}{C$\nu$B}
\newcommand{\fede}{f_{\rm EDE}}
\newcommand{\neff}{N_{\rm eff}}
\begin{document}

\title{What could we learn from the anisotropies of the cosmic neutrino background?\\ A look into the far, far future}

\author{Alessandro Melchiorri}
\affiliation{Physics Department and INFN, Universit\`a di Roma ``La Sapienza'', P.le Aldo Moro 2, 00185 Rome, Italy}

\date{\today}

\begin{abstract}
The cosmic neutrino background (C$\nu$B) should carry anisotropies analogous to those of the cosmic microwave background (CMB). Measuring them would require directional detection, which no known technique provides beyond the dipole, and up to $10^{16}$ captured neutrinos: neither the reader, unless very young, nor certainly the author will see it done. Since we know the C$\nu$B exists, we nevertheless ask what an ideal, cosmic-variance-limited observatory could teach us. We compute massless and massive C$\nu$B spectra consistently with the CMB, and perform Fisher forecasts that include all CMB--C$\nu$B cross-correlations. The C$\nu$B of an effectively massless eigenstate is, alone, a weak cosmological probe, but it is strongly correlated with the CMB and insensitive to reionization. Even combined with a cosmic-variance-limited CMB, it improves the errors on $A_s$, $n_s$ and $\tau_{\rm reio}$ by a factor $\simeq2$, those on $H_0$ and $N_{\rm eff}$ by $1.5$--$1.7$, and that on $H_0$ in early dark energy models by $1.6$. The most striking gain concerns neutrino density isocurvature, whose C$\nu$B--CMB correlation has the opposite sign to the adiabatic one. In the massless limit, adding the neutrino map to a cosmic-variance-limited CMB improves the marginalised error on an uncorrelated isocurvature mode by a factor of twelve; at fixed cosmology, full-sky simulations give a median 95\% upper limit of $1.9\times10^{-3}$ on ${\cal P}_{\delta_\nu}/{\cal P}_{\cal R}$. A separate low-multipole calculation for a number-density map retains comparable sensitivity at $m_1=0.3$~meV and shows a sharp loss by $m_1=1$~meV. In the massless limit, the C$\nu$B would also test the cosmological origin of the low CMB quadrupole and sharpen $Y_p$. For tensors, in our high-multipole extrapolation with free scalar running and $n_t=0$, the marginalised uncertainty approaches $\sigma(r)\simeq0.015$, far from $B$-mode sensitivities. For massive neutrinos, eigenstate-resolved maps would measure a lightest mass of $10$~meV with a precision of $\sim0.1$~meV, limited by the modelling of the local neutrino distribution. A detector able to resolve the capture lines would, however, already measure the masses spectroscopically: the anisotropies offer an independent, gravity-based check rather than the most economical route.

\end{abstract}

\maketitle

\section{Introduction}
\label{sec:intro}

The cosmic neutrino background (\CnB) is one of the most robust predictions of the hot Big Bang. Neutrinos decoupled from the primordial plasma at $T\sim 1$~MeV, i.e.\ at $z\sim 10^{10}$ and $t\sim 1$~s. They have free-streamed ever since, and today they should form a sea of $\simeq 56$~cm$^{-3}$ particles per degree of freedom with a temperature $T_\nu=(4/11)^{1/3}T_\gamma\simeq 1.945$~K. The \CnB\ has already been seen indirectly: through its contribution to the expansion rate, $\neff$, during big bang nucleosynthesis (BBN) and recombination; through the phase shift its free-streaming imprints on the acoustic peaks of the cosmic microwave background (CMB); and through the suppression of small-scale clustering that massive neutrinos produce. Even its anisotropies have been seen indirectly. The quadrupole of the free-streaming neutrino distribution sources an anisotropic stress, parametrised by the viscosity parameter $c_{\rm vis}^2$~\cite{Hu:1998kj}, which affects the CMB and matter spectra; combining WMAP and SDSS data gave the first indication that this stress is present, i.e.\ for primordial anisotropies in the \CnB~\cite{Trotta:2004ty}. The \CnB\ has never been detected directly.

In close analogy with the CMB, the \CnB\ is expected to be anisotropic. Its temperature (or number-density) fluctuations carry information about the metric perturbations that existed when the neutrinos decoupled. They also record every gravitational potential the neutrinos crossed on their way to us. For massless neutrinos the problem resembles the CMB without acoustic physics~\cite{Michney:2006mk}. For massive neutrinos the anisotropies are amplified by orders of magnitude during the non-relativistic phase and become a probe of the late-time large-scale structure~\cite{Hannestad:2009xu,Tully:2021key,Tully:2022ckl,Elbers:2023mdr}. They are also a sensitive probe of non-standard neutrino physics such as invisible decays~\cite{Terzaghi:2025}.

Measuring a \CnB\ anisotropy map is far beyond current or foreseeable technology. Even so, the question of what such a map could teach us is well posed and worth answering quantitatively. The \CnB\ is the second decoupling surface after the CMB that is accessible in principle. Its physics is entirely gravitational after $t\sim1$~s, and it is insensitive to recombination, reionization and baryonic acoustic physics. This makes it a natural cross-check of the cosmological model that does not rely on the photon-baryon fluid. Such a check is all the more interesting given current tensions, such as the Hubble tension, which has motivated new pre-recombination physics such as early dark energy (EDE)~\cite{Poulin:2018cxd,Smith:2019ihp}.

We want to be honest with the reader from the outset. Unless you were born quite recently, you are unlikely to see the measurements discussed in this paper carried out, and the author certainly will not. The reader looking for a forecast relevant to the next funding cycle may safely stop here. Yet physics has a respectable tradition of predictions made long before any experiment could test them. Pauli's neutrino waited a quarter of a century for Cowan and Reines. Einstein's gravitational waves waited a full century for LIGO. And unlike many objects of theoretical speculation, the \CnB\ is not a hypothesis: we know, with as much confidence as we know anything in cosmology, that it is there. Its imprint on the expansion rate, on the light elements and on the acoustic peaks of the CMB has already been measured. The only question is when someone will be clever, patient and well-funded enough to look at it directly. When that happens, it seems worth having worked out in advance what its anisotropies have to say.

In this paper we (i) review the state of the art of \CnB\ detection and quantify how far we are from an anisotropy measurement, (ii) define an \emph{ideal} \CnB\ observatory, limited only by cosmic variance, (iii) compute the angular power spectra and their cross-correlation with the CMB for massless neutrinos, and forecast the constraints on $\Lambda$CDM, $\neff$ and an axion-like EDE, (iv) extend the calculation to massive neutrinos, resolving the three mass eigenstates, (v) discuss the low CMB quadrupole, (vi) study the parameters of neutrino and nucleosynthesis physics: $Y_p$, the neutron lifetime, a lepton asymmetry and neutrino isocurvature, and (vii) analyse primordial tensor modes. The full CMB--\CnB\ cross-correlation is included throughout. Neglecting it can bias the forecasts in either direction: it discards sample-variance cancellation where the two maps are correlated, and it double-counts shared modes elsewhere (Secs.~\ref{sec:massless}, \ref{sec:ede} and \ref{sec:tensors}).

\section{Detecting the \CnB: where we stand}
\label{sec:status}

\subsection{Neutrino capture on $\beta$-unstable nuclei}

The only known detection channel with a realistic event rate is the threshold-less capture of relic neutrinos on $\beta$-unstable nuclei, first proposed by Weinberg~\cite{Weinberg:1962zza}:
\begin{equation}
\nu_e + {}^3{\rm H}\to {}^3{\rm He}^+ + e^- .
\end{equation}
For a single neutrino mass $m_\nu$, the signal is a line of electrons $2m_\nu$ above the $\beta$-decay endpoint (for three eigenstates, line $i$ lies at $\simeq m_i+m_{\rm light}$ above the global endpoint). Its rate $\Gamma_{\rm C\nu B}$ is set by the local number density $n_\nu$ (with cosmic mean $\bar n_\nu$) and the velocity-independent product of the capture cross section and the neutrino velocity, $\sigma v$. For 100~g of tritium one expects $\Gamma_{\rm C\nu B}\simeq4\,(8)$~yr$^{-1}$ for Dirac (Majorana) neutrinos at the cosmological mean density~\cite{Long:2014zva}. The KATRIN experiment, using gaseous molecular tritium, has set the current direct bound on the local overdensity, $\eta=n_\nu/\bar n_\nu<9.7\times10^{10}/\alpha$ (90\% C.L.), with $\alpha=1$ ($0.5$) for Majorana (Dirac) neutrinos~\cite{KATRIN:2022kkv}. This is roughly eleven orders of magnitude above the expected signal.

PTOLEMY~\cite{Betts:2013uya,PTOLEMY:2018jst,PTOLEMY:2019hkd} aims to close this gap with $\sim100$~g of atomic tritium bound to a solid substrate, together with ${\cal O}(50)$~meV energy resolution from RF tracking and transition-edge microcalorimetry. The zero-point motion of tritium bound to a substrate makes the emitted electron's energy intrinsically uncertain by $\sim0.5$~eV for flat graphene~\cite{Cheipesh:2021fmg,PTOLEMY:2022ldz}. This exceeds the required resolution by an order of magnitude, and substrates that delocalise the tritium wavefunction are under study. A demonstrator is being built at LNGS; it targets $50$~meV resolution and the neutrino mass as an intermediate goal~\cite{PTOLEMY:LP2025}.

\subsection{Directional information}

Capture experiments measure an \emph{energy} spectrum. The incoming relic neutrino has momentum $p_\nu\sim10^{-4}$--$10^{-3}$~eV, while the outgoing electron carries $\sim 140$~keV of momentum. The neutrino direction is therefore completely erased in the final-state kinematics. The only proposal so far to recover directional information exploits the angular dependence of the capture cross section on a \emph{polarised} tritium target~\cite{Lisanti:2014pqa}. The rate then depends on the angle between the neutrino momentum (and spin) and the polarisation axis. In the dominant fixed-helicity approximation, and after integrating over the electron direction, the total rate depends on the target axis through a kernel $W(\mu)=A+B\mu$, where $\mu$ is the cosine of the angle between the neutrino direction and the polarisation axis and $A$, $B$ are constants, so $W_\ell\propto\int d\mu\,W(\mu)P_\ell(\mu)=0$ for $\ell\ge2$. Rotating the polarisation axis therefore measures only the monopole and the dipole of the local distribution. Higher multipoles would require differential correlations with the outgoing electron~\cite{Akhmedov:2019}, whose reconstruction has not been demonstrated.

Coherent mechanical effects of first order in the Fermi constant $G_F$, such as the Stodolsky torque on polarised electrons~\cite{Stodolsky:1974aq}, or ${\cal O}(G_F^2)$ ``neutrino wind'' forces on macroscopic test masses~\cite{Hagmann:1999kf}, are in principle sensitive to the direction of the relative \CnB\ flux. The predicted Stodolsky energy splitting in the minimally extended Standard Model is $\Delta E\sim10^{-36}$~eV for a maximal helicity asymmetry~\cite{Perez-Gonzalez:2024}. Present torsion balances reach $\Delta E\sim10^{-28}$~eV and SQUID-based concepts $\sim10^{-32}$~eV~\cite{Rostagni:2023}. These techniques too would at best measure a dipole. Finally, resonant absorption of ultra-high-energy cosmic neutrinos on relic neutrinos at the $Z$ pole~\cite{Weiler:1982qy,Eberle:2004ua} is directional by construction. It would, however, measure column densities towards a handful of extremely energetic sources rather than a full-sky map.

\subsection{How far is an anisotropy map?}

Suppose a detector could assign a direction to every captured neutrino with negligible angular error. A map of the relative number density $\delta_n\equiv\delta n_\nu/n_\nu$ built from $N_{\rm ev}$ events has white shot noise
\begin{equation}
N_\ell=\frac{4\pi}{N_{\rm ev}} .
\label{eq:shot}
\end{equation}
For massless neutrinos $\delta_n=3\Theta$ and $\ell(\ell+1)C_\ell^{\Theta}/2\pi\simeq10^{-10}$ (Sec.~\ref{sec:massless}). With $C_\ell^{\delta_n}=9C_\ell^{\Theta}$, equality between noise and signal power at $\ell=10$ requires $N_{\rm ev}=4\pi/C_\ell^{\delta_n}\simeq2\times10^{11}$ events, i.e.\ $\sim5\times10^{10}$ years of a 100~g tritium target at the nominal capture rate, before any efficiency loss. Reaching the cosmic-variance limit up to $\ell\sim10^3$ would require $N_{\rm ev}\gtrsim10^{16}$. For massive neutrinos the large-scale anisotropies are amplified to $\delta_n$ of several per cent (Sec.~\ref{sec:massive}). For the heaviest eigenstate, equality between noise and signal at $\ell=2$ then requires only $N_{\rm ev}\simeq3\times10^3$ captures of that state (more for lighter states and higher multipoles). In the inverted ordering, where the heavy states dominate the capture rate, this is still $\sim10^3$ PTOLEMY-years; in the normal ordering the heavy state is $\nu_3$, with $|U_{e3}|^2\simeq0.02$, and $\sim3.5\times10^4$ years are needed. In both cases this is before any angular reconstruction, for which no technique exists beyond the dipole. In event statistics alone, the massless measurement is ten to sixteen orders of magnitude beyond reach. In what follows we take the forecasts below as an upper bound on the information content of the \CnB\ sky. They are not a projection for any foreseeable experiment.

\subsection{An ideal \CnB\ observatory}

We define an ideal observatory by the following properties:
\begin{itemize}
\item full-sky coverage and perfect angular reconstruction of each event;
\item $N_{\rm ev}\to\infty$, so that the measurement is limited by cosmic variance;
\item energy resolution $\sigma_E$ much smaller than the mass differences $\Delta m_{ij}=|m_i-m_j|$ between the eigenstates (of masses $m_i$, the lightest being $m_{\rm light}$), so that the three mass eigenstates appear as separate capture lines and give three separate maps $\delta_{n,i}(\hat{\bm n})$ (the capture line of eigenstate $i$ lies at $\simeq m_i+m_{\rm light}$ above the global endpoint, neglecting recoil and thermal motion; in the normal ordering with $m_{\rm light}=10$~meV the two closest lines are $\simeq3.2$~meV apart, in the inverted ordering the two heavy lines only $\simeq0.7$--$0.8$~meV apart);
\item no sensitivity to the momentum of the captured neutrino. We forecast the number-density contrast of each eigenstate, defined in Sec.~\ref{sec:formalism}. A Dirac capture map weights each momentum by $1+v$, as discussed in Sec.~\ref{sec:nuphys};
\item the local, non-linear contribution of the Milky Way and Local Group, and the observer's motion, are assumed perfectly modelled and removed. We restrict to multipoles where linear theory applies (Sec.~\ref{sec:massive}).
\end{itemize}
The observatory is idealised in every respect except the one that matters for the physics: it sees only what the \CnB\ itself carries.

\section{Formalism}
\label{sec:formalism}

\subsection{Line-of-sight solution for a collisionless species}

We work in the conformal Newtonian gauge, $ds^2=a^2(\tau)[-(1+2\psi)d\tau^2+(1-2\phi)d\bm x^2]$, where $\tau$ is conformal time, $a$ the scale factor and $\phi$, $\psi$ the two metric potentials; dots denote $d/d\tau$, and $\tau_0$ is the present conformal time. We follow the notation of Ma \& Bertschinger~\cite{Ma:1995ey}. After decoupling, the phase-space distribution of each neutrino mass eigenstate is $f=f_0(q)[1+\Psi(\bm k,q,\hat{\bm n},\tau)]$, where $\bm k$ is the Fourier wavevector ($k=|\bm k|$), $\hat{\bm n}$ the direction of the neutrino momentum, $p$ its physical momentum, $q=ap$ the comoving momentum, and $f_0(q)=[e^{q/T_\nu}+1]^{-1}$ the relativistic Fermi--Dirac distribution with present temperature $T_\nu$. The collisionless Boltzmann equation reads~\cite{Ma:1995ey}
\begin{equation}
\dot\Psi+i\frac{q}{\epsilon}k\mu\Psi+\frac{d\ln f_0}{d\ln q}\Big[\dot\phi-i\frac{\epsilon}{q}k\mu\,\psi\Big]=0 ,
\label{eq:boltz}
\end{equation}
with $m$ the mass of the eigenstate, $\epsilon=\sqrt{q^2+a^2m^2}$ its comoving energy and $\mu=\hat{\bm k}\cdot\hat{\bm n}$. We define the comoving distance travelled by a particle of momentum $q$ between $\tau$ and today,
\begin{equation}
D_q(\tau)=\int_\tau^{\tau_0}\frac{q}{\epsilon(\tau')}\,d\tau' ,
\end{equation}
and the temperature-like perturbation $\Theta_q\equiv\Psi/(-d\ln f_0/d\ln q)$. Equation~\eqref{eq:boltz} can then be integrated along the trajectory. Expanding in Legendre multipoles and integrating the $\psi$ term by parts, using $d j_\ell(kD_q)/d\tau=-k(q/\epsilon)j_\ell'(kD_q)$, gives
\begin{multline}
\Theta_{q,\ell}(k)=\big[\Theta_0+\psi\big]_{\tau_i}\,j_\ell\big(kD_q(\tau_i)\big)\\
+\int_{\tau_i}^{\tau_0}d\tau\;j_\ell\big(kD_q(\tau)\big)\left[\dot\phi+\frac{d}{d\tau}\Big(\frac{\epsilon^2}{q^2}\psi\Big)\right] .
\label{eq:los}
\end{multline}
Here $j_\ell$ is the spherical Bessel function, the multipoles are defined by $\Theta_q(k,\mu)=\sum_\ell(-i)^\ell(2\ell+1)\Theta_{q,\ell}(k)P_\ell(\mu)$ with $P_\ell$ the Legendre polynomials, $\Theta_0$ is the initial monopole, and $\tau_i$ is an initial time at which all modes of interest are superhorizon and the neutrinos are ultra-relativistic, and we have neglected the initial $\ell\ge1$ moments, which are suppressed by $(k\tau_i)$. For $m=0$ ($\epsilon=q$, $D=\tau_0-\tau$), Eq.~\eqref{eq:los} reduces to the familiar Sachs--Wolfe (SW) plus integrated Sachs--Wolfe (ISW) result~\cite{Michney:2006mk}. For massive neutrinos the factor $\epsilon^2/q^2=1+a^2m^2/q^2$ amplifies the late-time potentials by orders of magnitude~\cite{Tully:2021key}. Meanwhile $D_q(\tau)$ saturates, so the ``last-scattering surface'' of a slow neutrino lies much closer than the photon one.

For massless neutrinos we report the temperature anisotropy $\Theta$. For massive neutrinos we forecast the number-density contrast of each eigenstate (a Dirac capture map further weights each momentum by $1+v$, see Sec.~\ref{sec:nuphys}),
\begin{multline}
\delta_n(\hat{\bm n})=\frac{\int dq\,q^2f_0\,\Psi}{\int dq\,q^2 f_0}\\
=3\,\frac{\int dq\,q^2 f_0\,(-d\ln f_0/d\ln q)\,\Theta_q}{\int dq\,q^2 f_0\,(-d\ln f_0/d\ln q)}\equiv3\,\Theta_n ,
\end{multline}
which we evaluate with an eight-point generalised Gauss--Laguerre quadrature (weight $y^3e^{-y}$, with $y=q/T_\nu$). The same expression holds for a non-zero chemical potential $\xi=\mu_\nu/T_\nu$, with $f_0=[e^{q/T_\nu-\xi}+1]^{-1}$. We normalise the massive maps to the ``density temperature'' $\Theta_n$, which coincides with $\Theta$ in the massless limit. Each map is expanded in spherical harmonics, $X(\hat{\bm n})=\sum_{\ell m}a^X_{\ell m}Y_{\ell m}(\hat{\bm n})$, with $\langle a^X_{\ell m}a^{Y*}_{\ell'm'}\rangle=C_\ell^{XY}\delta_{\ell\ell'}\delta_{mm'}$. Angular spectra between any pair of tracers $X,Y\in\{T,E,\nu_0,\nu_1,\nu_2,\nu_3\}$ follow from
\begin{equation}
C_\ell^{XY}=4\pi\int d\ln k\;{\cal P}_{\cal R}(k)\,\Theta^X_\ell(k)\,\Theta^Y_\ell(k) ,
\end{equation}
where ${\cal P}_{\cal R}=A_s(k/k_*)^{n_s-1}$ is the dimensionless primordial curvature power spectrum, with amplitude $A_s$, spectral index $n_s$ and pivot $k_*=0.05$~Mpc$^{-1}$. For the CMB, $\Theta^T_\ell$ and $\Theta^E_\ell$ are the temperature and $E$-mode transfer functions, obtained by line-of-sight integration of the \textsc{class} source functions~\cite{Seljak:1996is}; for the \CnB, $\Theta^{\nu}_\ell$ is Eq.~\eqref{eq:los} (or its momentum average $\Theta_n$).

\subsection{Numerical implementation}

The metric potentials $\phi(k,\tau)$ and $\psi(k,\tau)$, and the initial conditions, are obtained from \textsc{class}~\cite{Blas:2011rf} (v3.4) on 320 redshifts between $z_i=10^6$ and $z=0$. We force \textsc{class} to start the integration of every mode well before $z_i$ (\texttt{start\_small\_k\_at\_tau\_c\_over\_tau\_h}$=10^{-6}$, \texttt{start\_large\_k\_at\_tau\_h\_over\_tau\_k}$=0.005$), so that the initial transient of the solver has decayed when the line-of-sight integration begins. For the axion-like EDE model we use \textsc{AxiCLASS}~\cite{Poulin:2018dzj,Smith:2019ihp}. Since its scalar-field module runs only in synchronous gauge, we use its Newtonian potentials and transform the initial neutrino density with $\delta^{\rm N}=\delta^{\rm S}-4{\cal H}\alpha$, $\alpha=(h'+6\eta')/2k^2$, where N and S label the two gauges, ${\cal H}=\dot a/a$ is the conformal Hubble rate, and $h$, $\eta$ are the synchronous-gauge metric potentials of Ref.~\cite{Ma:1995ey} (primes denote $d/d\tau$). We validated this procedure against Newtonian-gauge \textsc{class} in $\Lambda$CDM to better than $0.1\%$. The CMB temperature and $E$-mode transfer functions are computed from the \textsc{class} source functions with our own line-of-sight integration, on the same $k$ grid as the neutrino ones. This guarantees consistent cross-spectra. Our unlensed $C_\ell^{TT}$ and $C_\ell^{EE}$ agree with \textsc{class} to $\lesssim0.1\%$ for $2\le\ell\le2500$, and our massless \CnB\ spectra agree with an independent Newtonian-gauge calculation to $\lesssim0.3\%$.

Resolving the Bessel oscillations up to $\ell=2500$ requires a dense $k$ sampling. For the massless spectra we use 36\,000 logarithmically spaced points in $10^{-5}<k<0.6$~Mpc$^{-1}$ and 150 \textsc{class} points per decade. We tested convergence separately in each numerical ingredient (Table~\ref{tab:conv}). (i) Raising $k_{\max}$ from $0.3$ to $0.6$~Mpc$^{-1}$ changes $C_\ell^{\nu}$ by $0.6\%$, $2.5\%$ and $4.6\%$ at $\ell=1000$, $2000$ and $2500$, and $\partial\ln C_\ell/\partial\omega_c$ by up to $26\%$ at $\ell=2500$. The feature near $\ell\simeq2200$ in our first calculation was an artefact of the cut. (ii) Starting the solver earlier changes the low-$\ell$ amplitude by $\simeq3\%$. With the default settings, small-$k$ modes still carry a residual transient at $z=3\times10^5$, at the level of $0.3\%$ in $\phi+\psi$, which the line-of-sight integral converts into a $3\%$ error on the SW$+$ISW sum. (iii) Moving $z_i$ from $3\times10^5$ to $10^6$ changes the spectrum by $\lesssim1\%$ at $\ell\lesssim500$ and by $3.5\%$ at $\ell=2500$, where $k\tau_i$ is no longer negligible. All massless results in this paper use the converged settings. The adiabatic \CnB--CMB correlation relevant for Sec.~\ref{sec:nuphys} is stable: $1-(\rho^{\nu T}_2)^2=0.00519$ and $0.00521$ for two independent $k$ grids, and $0.00538$ with the earlier solver start. A first attempt with ten times coarser sampling produced spurious constraining power from aliasing in the numerical derivatives. Between the original and converged settings, the combined CMB$+$\CnB\ errors of Table~\ref{tab:lcdm} change by less than $8\%$ (e.g.\ $\sigma(\neff)$ with Planck-like data from $0.052$ to $0.048$), the NID errors by $<10\%$, and the tensor errors by $<2\%$; the exception is $\sigma(Y_p)$ with both $Y_p$ and $\neff$ free, which increases by $24\%$. The \CnB-only errors are much less robust (up to a factor $\sim3$ for the most degenerate directions, $\neff$ and $\omega_c$), and should be read as order-of-magnitude indications. For the massive eigenstates, the converged settings change the spectra by $\lesssim1\%$ and leave $\partial\ln C_\ell/\partial m$ unchanged to better than $10^{-4}$, so the parameter derivatives of the massive forecasts were not recomputed. Doubling the number of momentum nodes from 8 to 16 changes the spectra by $<0.4\%$, and the $m_{\rm light}$ forecast is stable to $<10\%$ when the finite-difference step is varied from $4$ to $0.5$~meV.

\begin{table}
\caption{Convergence of the massless \CnB\ spectrum: fractional change of $C_\ell^{\nu}$ with respect to the original settings ($k_{\max}=0.3$~Mpc$^{-1}$, $z_i=3\times10^5$, default solver start).}
\label{tab:conv}
\begin{ruledtabular}
\begin{tabular}{lccccc}
 & $\ell=10$ & $100$ & $1000$ & $2000$ & $2500$\\
\hline
$k_{\max}=0.6$ & $0.0\%$ & $0.0\%$ & $0.6\%$ & $2.5\%$ & $4.6\%$\\
early solver start & $2.9\%$ & $0.3\%$ & $0.0\%$ & $0.0\%$ & $0.0\%$\\
early start $+$ $z_i=10^6$ & $3.0\%$ & $0.8\%$ & $1.7\%$ & $3.0\%$ & $3.5\%$\\
\end{tabular}
\end{ruledtabular}
\end{table}

\subsection{Fisher forecasts}

For a set of full-sky, cosmic-variance-limited tracers the Fisher matrix is
\begin{equation}
F_{\alpha\beta}=\sum_\ell\frac{2\ell+1}{2}\,{\rm Tr}\Big[{\bf C}_\ell^{-1}\partial_\alpha{\bf C}_\ell\,{\bf C}_\ell^{-1}\partial_\beta{\bf C}_\ell\Big] ,
\end{equation}
where $\theta_\alpha$ are the cosmological parameters, $\partial_\alpha\equiv\partial/\partial\theta_\alpha$, and ${\bf C}_\ell$ is the full covariance matrix of all tracers (CMB $T$, $E$ and the \CnB\ maps), \emph{including all cross-spectra}. Our baseline parameters are the physical baryon and cold-dark-matter densities $\omega_b=\Omega_bh^2$ and $\omega_c=\Omega_ch^2$, the Hubble constant $H_0=100\,h$~km\,s$^{-1}$\,Mpc$^{-1}$, $\ln(10^{10}A_s)$, $n_s$, the reionization optical depth $\tau_{\rm reio}$ (not to be confused with the conformal time $\tau$) and, where stated, the effective number of relativistic species $\neff$; $\sigma(p)$ denotes the marginalised $1\sigma$ error on $p$. We also refer to the redshift of matter--radiation equality $z_{\rm eq}$, the comoving sound horizon $r_s$, the angular-diameter distance to recombination $D_A$ and the acoustic angular scale $\theta_s=r_s/D_A$. Derivatives are taken by two-sided finite differences. The \CnB\ and cross-spectra are computed on 45 logarithmically spaced multipoles between 2 and 2500 (30 for the EDE model), and the sum over $\ell$ is performed with band weights $\sum_{\ell\in{\rm band}}(2\ell+1)/2$. To capture the acoustic structure of the CMB exactly, CMB-only forecasts use the full-$\ell$ \textsc{class} spectra, and the CMB$+$\CnB\ forecasts are obtained by adding to the full-$\ell$ CMB Fisher matrix the band-weighted information gain, $F^{\rm joint}-F^{\rm CMB}$, evaluated on the sparse grid. For the CMB alone, the sparse and full-$\ell$ evaluations agree to better than $10\%$. We consider the \CnB\ alone; a CMB experiment with Planck-like white noise (33~$\mu$K-arcmin in temperature, $\sqrt2$ times higher in polarisation, $7'$ beam) and $2\le\ell\le2500$; a cosmic-variance-limited CMB (``CMB-CV'') over the same range; and their combinations with the \CnB. We do not include CMB lensing. Our CMB constraints on parameters that are mostly probed by lensing, notably the neutrino mass, are therefore conservative.

\section{Massless neutrinos}
\label{sec:massless}

\subsection{Angular power spectrum}

Throughout this section, and in Secs.~\ref{sec:ede}, \ref{sec:quadrupole}, \ref{sec:nuphys} and \ref{sec:tensors}, ``massless'' refers to a mass eigenstate that is still relativistic today. As shown for the isocurvature test in Sec.~\ref{sec:nuphys} (Table~\ref{tab:nidmass}), this requires $m_{\rm light}\lesssim0.1$--$0.3$~meV, depending on the observable: already at $1$~meV the low-$\ell$ spectrum is dominated by late-time potentials and decorrelates from the CMB. Oscillation data allow such a state, but do not require it.

\begin{figure*}
\centering
\includegraphics[width=0.95\textwidth]{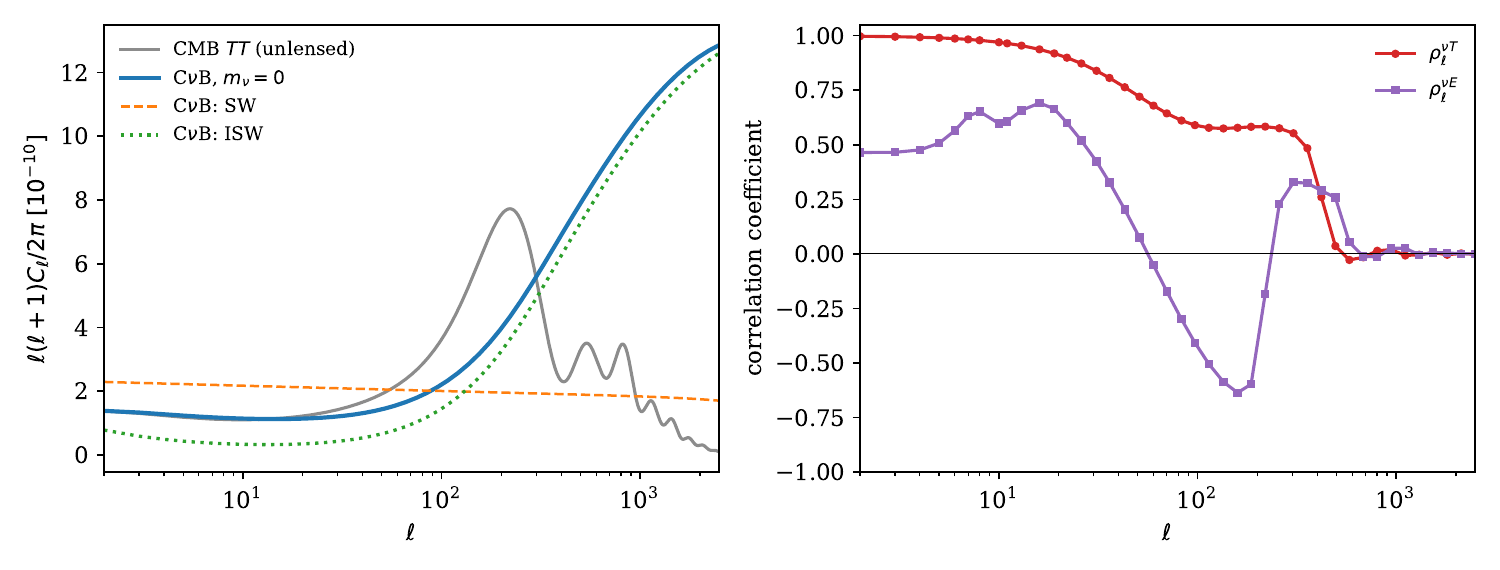}
\caption{\emph{Left:} angular power spectrum of the massless \CnB\ (blue) compared with the unlensed CMB temperature spectrum (grey), with the Sachs--Wolfe (dashed) and integrated Sachs--Wolfe (dotted) contributions. \emph{Right:} correlation coefficients of the \CnB\ map with the CMB temperature ($\rho^{\nu T}$) and $E$-mode polarisation ($\rho^{\nu E}$).}
\label{fig:spectra_massless}
\end{figure*}

The left panel of Fig.~\ref{fig:spectra_massless} shows the \CnB\ temperature power spectrum for massless neutrinos in the Planck 2018 $\Lambda$CDM cosmology~\cite{Planck:2018vyg}, compared with the unlensed CMB $TT$ spectrum. On the largest scales the two spectra coincide, $\ell(\ell+1)C_\ell/2\pi\simeq1.1\times10^{-10}$, because both are set by superhorizon potentials. In detail, however, the \CnB\ SW plateau comes from the radiation era, $\Theta_0+\psi=\psi/2$ in our conventions. Its anticorrelation with the early ISW reduces the total below the SW term alone. The \CnB\ has no acoustic peaks: at the epoch of neutrino decoupling, every scale that is observable today ($k\lesssim10\,{\rm Mpc}^{-1}$, $\ell\lesssim10^{5}$) was far outside the horizon. Above $\ell\sim100$ the spectrum is instead dominated by the ISW effect accumulated during radiation domination. Modes entering the horizon before matter--radiation equality see their potentials decay almost completely, and the free-streaming neutrinos collect the full energy shift. In the CMB the same decay drives the acoustic oscillations of the tightly coupled photon--baryon fluid. The \CnB\ spectrum therefore rises monotonically and reaches $\ell(\ell+1)C_\ell/2\pi\simeq1.2\times10^{-9}$ at $\ell\sim2000$, about ten times its own low-$\ell$ plateau and 1.5 times the CMB value at the first peak, and keeps growing slowly towards a plateau of $\simeq1.3\times10^{-9}$ set by modes that entered the horizon deep in the radiation era. The \CnB\ is unpolarised and has no Silk damping.

The right panel of Fig.~\ref{fig:spectra_massless} shows the correlation coefficients $\rho^{XY}_\ell=C_\ell^{XY}/\sqrt{C_\ell^{XX}C_\ell^{YY}}$. At low multipoles the \CnB\ and CMB temperature maps are almost perfectly correlated ($\rho^{\nu T}>0.95$ for $\ell\lesssim13$, $0.91$ at $\ell=20$), since they image the same superhorizon modes from two shells only $\simeq280$~Mpc apart. The correlation stays at $\rho\simeq0.6$ up to $\ell\simeq400$ and vanishes above $\ell\sim600$, where the CMB transfer function oscillates and averages out against the smooth \CnB\ one. The correlation with $E$ modes changes sign with the acoustic phase of the polarisation transfer function. A joint analysis must therefore treat the two backgrounds as correlated tracers of the same primordial field. Treating them as independent misses the multi-tracer gain discussed below.

\subsection{Parameter forecasts}

Table~\ref{tab:lcdm} lists the forecast $1\sigma$ errors for $\Lambda$CDM$+\neff$ and for $\Lambda$CDM. The \CnB\ alone is a poor cosmological probe compared with the CMB. Even with $\ell_{\max}=2500$ and no noise it gives $\sigma(\neff)\simeq4$ and $\sigma(H_0)\simeq20$~km\,s$^{-1}$\,Mpc$^{-1}$. The reason is the lack of a standard ruler. Without acoustic peaks there is no $\theta_s$, and every parameter changes the spectrum only through smooth, broad-band tilts and amplitude changes. The spectrum is mostly sensitive to the epoch of equality, through the amount of radiation-era ISW. This is why $\omega_c$ and $\neff$ are $98\%$ correlated in the \CnB-only Fisher matrix: the \CnB\ measures essentially $z_{\rm eq}$.

The picture changes when the \CnB\ is combined with the CMB. With the full covariance, adding an ideal \CnB\ to a Planck-like CMB experiment reduces the errors on $\ln(10^{10}A_s)$, $n_s$ and $\tau_{\rm reio}$ by a factor 2.4--3.2. The errors on $H_0$ and $\neff$ shrink by a factor $2.1$--$2.3$. Two effects contribute:
\begin{enumerate}
\item The \CnB\ does not scatter off free electrons, so it measures $A_s$ without the $A_se^{-2\tau_{\rm reio}}$ degeneracy. This breaks the chain $\tau_{\rm reio}\to A_s\to n_s\to\omega_b,\omega_c$.
\item Where the two maps are correlated, the joint analysis benefits from sample-variance cancellation~\cite{Seljak:2008xr}. Ratios of the two transfer functions are measured without the cosmic variance of the underlying primordial field.
\end{enumerate}
In this case, ignoring the cross-correlation makes the forecasts slightly \emph{worse}, by $\sim5$--$10\%$, rather than better. Restricting the \CnB\ to $\ell\le100$ gives only $\lesssim12\%$ improvements; most of the gain comes from $100<\ell<2500$, where the \CnB\ signal is dominated by the radiation-era ISW. Even against a cosmic-variance-limited CMB, the \CnB\ still improves $A_s$ and $\tau_{\rm reio}$ by a factor $\sim2$ and $H_0$ by $30\%$.

\begin{table*}
\caption{Forecast $1\sigma$ errors for massless neutrinos. Upper block: $\Lambda$CDM$+\neff$; lower block: $\Lambda$CDM ($\neff=3.044$). ``Planck-like'' and ``CMB-CV'' use unlensed $TT$, $TE$, $EE$ with $2\le\ell\le2500$. Combinations with the \CnB\ include all cross-spectra. $H_0$ in km\,s$^{-1}$\,Mpc$^{-1}$.}
\label{tab:lcdm}
\begin{ruledtabular}
\begin{tabular}{lccccccc}
 & $10^4\sigma(\omega_b)$ & $10^3\sigma(\omega_c)$ & $\sigma(H_0)$ & $10^3\sigma(\ln10^{10}A_s)$ & $10^3\sigma(n_s)$ & $\sigma(\neff)$ & $10^3\sigma(\tau_{\rm reio})$\\
\hline
\CnB, $\ell\le500$ & 174 & 129 & 38 & 171 & 41 & 7.1 & --\\
\CnB, $\ell\le2500$ & 68 & 60 & 20 & 74 & 18 & 3.8 & --\\
Planck-like & 1.5 & 1.8 & 0.93 & 7.5 & 5.7 & 0.11 & 2.8\\
Planck-like $+$ \CnB & 1.0 & 1.2 & 0.44 & 2.9 & 1.8 & 0.048 & 1.2\\
CMB-CV & 0.39 & 0.69 & 0.32 & 3.6 & 2.6 & 0.035 & 1.6\\
CMB-CV $+$ \CnB & 0.34 & 0.57 & 0.22 & 1.7 & 1.3 & 0.021 & 0.70\\
\hline
\CnB, $\ell\le500$ & 111 & 24 & 28 & 41 & 26 & -- & --\\
\CnB, $\ell\le2500$ & 33 & 11 & 19 & 11 & 6.1 & -- & --\\
Planck-like & 1.0 & 0.99 & 0.44 & 5.9 & 2.7 & -- & 2.8\\
Planck-like $+$ \CnB & 0.95 & 0.83 & 0.38 & 2.9 & 1.6 & -- & 0.72\\
CMB-CV & 0.26 & 0.51 & 0.20 & 3.4 & 1.5 & -- & 1.6\\
CMB-CV $+$ \CnB & 0.24 & 0.45 & 0.17 & 1.7 & 1.1 & -- & 0.39\\
\end{tabular}
\end{ruledtabular}
\end{table*}

\section{Early dark energy}
\label{sec:ede}

Early dark energy~\cite{Poulin:2018cxd,Smith:2019ihp} is one of the most studied attempts to solve the Hubble tension. An axion-like field, frozen at early times, contributes a fraction $\fede$ of the total energy density around a critical redshift $z_c\sim3000$--$4000$ (scale factor $a_c=1/(1+z_c)$), after starting from an initial misalignment angle $\theta_i=\varphi_i/f_a$. It then decays faster than radiation. This shrinks the sound horizon and raises the $H_0$ value inferred from the CMB. Since the massless \CnB\ spectrum is dominated by the ISW effect accumulated around matter--radiation equality, it should respond directly to an extra energy component at $z\sim z_c$.

\begin{figure*}
\centering
\includegraphics[width=0.95\textwidth]{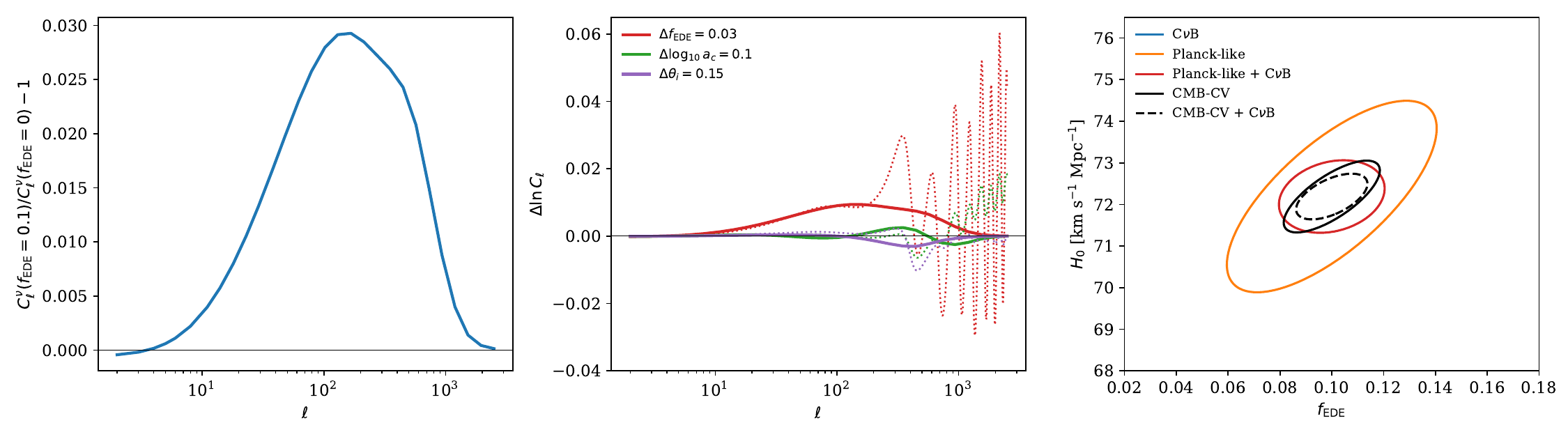}
\caption{\emph{Left:} fractional change of the massless \CnB\ spectrum for $\fede=0.1$ relative to $\fede=0$, other parameters fixed. \emph{Centre:} response of the \CnB\ (solid) and CMB $TT$ (dotted) spectra to steps in the EDE parameters. \emph{Right:} $68\%$ C.L. forecast contours in the $\fede$--$H_0$ plane, marginalised over all other parameters. The \CnB-only contour extends beyond the plotted range.}
\label{fig:ede}
\end{figure*}

We take the potential $V\propto[1-\cos(\varphi/f_a)]^3$ for the axion field $\varphi$ with decay constant $f_a$ and parametrise the model with $(\fede,\log_{10}a_c,\theta_i)$. The fiducial cosmology is close to the best fit of Ref.~\cite{Smith:2019ihp}: $\fede=0.10$, $\log_{10}a_c=-3.56$, $\theta_i=2.83$, $H_0=72.2$~km\,s$^{-1}$\,Mpc$^{-1}$, $\omega_c=0.1306$, $n_s=0.989$. The left panel of Fig.~\ref{fig:ede} shows the fractional change in the \CnB\ spectrum when $\fede$ goes from $0.10$ to zero at fixed other parameters. EDE produces a smooth, $\simeq3\%$ excess peaking at $\ell\simeq150$, corresponding to modes that enter the horizon at $z\sim z_c$. There the extra pressure-supported component speeds up the decay of the potentials and enhances the early ISW. The right panel compares the response of the \CnB\ and of the CMB $TT$ spectrum to the three EDE parameters. Below $\ell\sim200$ the two respond almost identically to $\fede$. At higher multipoles the CMB response is dominated by the phase shift of the acoustic peaks, i.e.\ by the change in $r_s/D_A$, which the \CnB\ cannot see. The \CnB\ response to $z_c$ and $\theta_i$ is at the $0.2\%$ level.

\begin{table*}
\caption{Forecast $1\sigma$ errors for axion-like EDE ($n=3$) plus $\Lambda$CDM$+\neff$ around the fiducial model of Sec.~\ref{sec:ede}; $\sigma(\omega_b)$ is omitted for brevity. In the ``no cross'' row the CMB and the \CnB\ are treated as independent, i.e.\ the covariance is block diagonal with all \CnB--CMB cross-spectra set to zero. $H_0$ in km\,s$^{-1}$\,Mpc$^{-1}$.}
\label{tab:ede}
\begin{ruledtabular}
\begin{tabular}{lcccccccc}
 & $10^3\sigma(\omega_c)$ & $\sigma(H_0)$ & $10^3\sigma(\ln10^{10}A_s)$ & $10^3\sigma(n_s)$ & $\sigma(\neff)$ & $\sigma(f_{\rm EDE})$ & $\sigma(\log_{10}a_c)$ & $\sigma(\theta_i)$\\
\hline
\CnB & 172 & 47 & 163 & 42 & 8.1 & 0.14 & 0.37 & 3.3\\
Planck-like & 3.9 & 1.5 & 9.4 & 7.9 & 0.13 & 0.027 & 0.047 & 0.059\\
Planck-like $+$ \CnB & 2.1 & 0.58 & 3.6 & 1.8 & 0.075 & 0.013 & 0.028 & 0.051\\
Planck-like $+$ \CnB\ (no cross) & 2.3 & 0.65 & 3.7 & 1.9 & 0.097 & 0.017 & 0.035 & 0.057\\
CMB-CV & 1.4 & 0.57 & 4.0 & 3.1 & 0.039 & 0.012 & 0.021 & 0.038\\
CMB-CV $+$ \CnB & 1.1 & 0.36 & 1.8 & 1.3 & 0.033 & 0.0091 & 0.016 & 0.036\\
\end{tabular}
\end{ruledtabular}
\end{table*}

The forecasts are given in Table~\ref{tab:ede} and in the right panel of Fig.~\ref{fig:ede}. On its own, the \CnB\ cannot detect the fiducial EDE ($\sigma(\fede)=0.14$), and it leaves $z_c$ and $\theta_i$ unconstrained. Without a ruler, the broad-band EDE excess is degenerate with $\omega_c$, $\neff$ and $A_s$. Combined with a Planck-like CMB, however, the \CnB\ halves the error on $\fede$ (from $0.027$ to $0.013$) and on $\log_{10}a_c$, and reduces $\sigma(H_0)$ from $1.5$ to $0.58$~km\,s$^{-1}$\,Mpc$^{-1}$. As for $\Lambda$CDM, the gain comes from the $\tau_{\rm reio}$-independent amplitude and from sample-variance cancellation. These break the $\fede$--$n_s$--$\omega_c$ degeneracy that characterises EDE fits, and they help on top of a cosmic-variance-limited CMB as well ($\sigma(H_0)$ from $0.57$ to $0.36$~km\,s$^{-1}$\,Mpc$^{-1}$). Neglecting the cross-correlation would again underestimate the improvement (``no cross'' row). The fact that $z_c$ and $\theta_i$ lose identifiability as $\fede\to0$ implies that $\fede/\sigma(\fede)$ at the fiducial $\fede=0.1$ is not by itself a measure of the evidence for the model; that would require a likelihood comparison with the best-fit $\Lambda$CDM, which we leave for future work.

The \CnB\ sees EDE only through the expansion history and the decay of the potentials, not through the sound horizon. This suggests a consistency test. Any modification of the pre-recombination expansion that solves the Hubble tension must leave a definite imprint on the \CnB\ ISW spectrum. Conversely, a signal seen in the CMB acoustic phases and absent in the \CnB\ would point to physics acting on the photon--baryon plasma or on recombination itself (e.g.\ a varying electron mass or primordial magnetic fields), rather than to an extra energy component.

\section{Massive neutrinos}
\label{sec:massive}

\subsection{Spectra of the three mass eigenstates}

Neutrino oscillations require at least two massive eigenstates, with $m_2\ge8.6$~meV and $m_3\ge50$~meV in the normal ordering (NO), and $m_{1,2}\ge49$~meV in the inverted ordering (IO)~\cite{Esteban:2020cvm}. A particle with $q\simeq3.15\,T_\nu$ becomes non-relativistic at $1+z_{\rm nr}\simeq m/(5.3\times10^{-4}\,{\rm eV})$: $z_{\rm nr}\simeq15$ for $m=8.7$~meV and $z_{\rm nr}\simeq93$ for $m=50$~meV. From then on, Eq.~\eqref{eq:los} differs from the massless case in two ways. First, the source term $d(\epsilon^2\psi/q^2)/d\tau$ grows as $a^2m^2/q^2$ and dominates over the primordial contribution on large angular scales. Second, the distance $D_q(\tau)$ saturates: a typical 50~meV neutrino reaching us today has travelled only $D\simeq2.6$~Gpc since decoupling ($1.4$~Gpc for $q=T_\nu$), against $14$~Gpc for a photon. The \CnB\ sky of a massive eigenstate is therefore a projection of the gravitational potentials within a few Gpc, weighted towards late times.

\begin{figure*}
\centering
\includegraphics[width=0.95\textwidth]{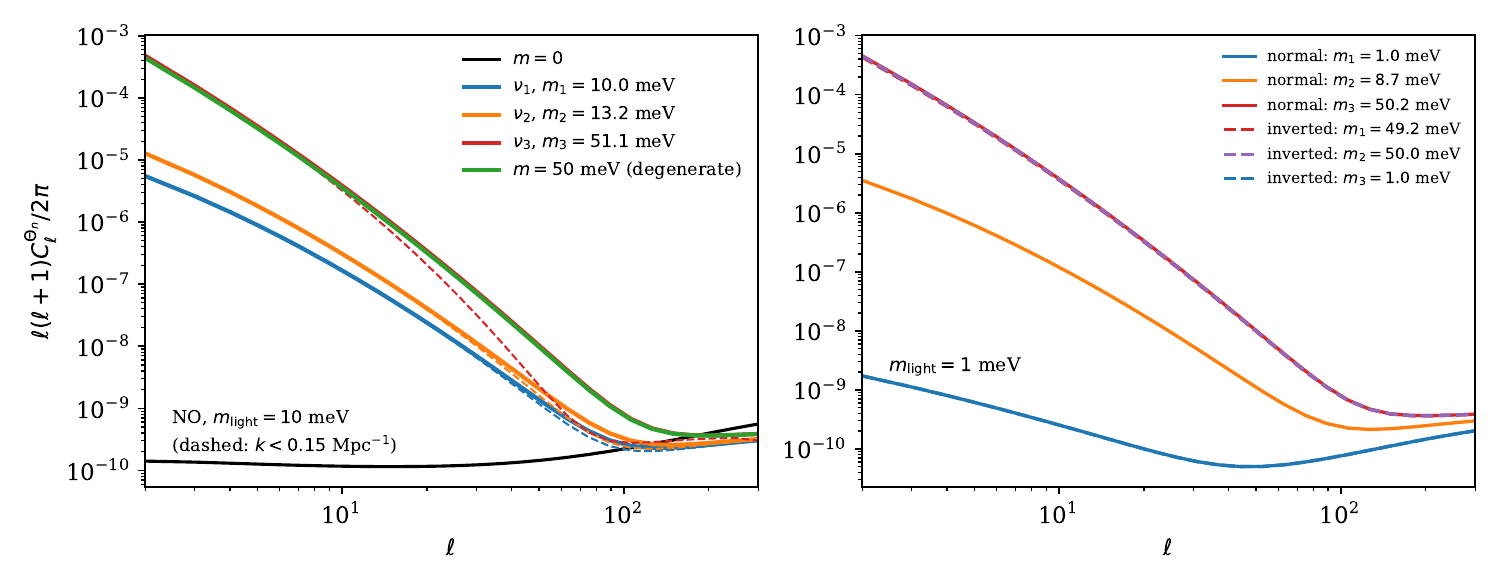}
\caption{Angular power spectra of the number-density temperature $\Theta_n=\delta_n/3$ of each mass eigenstate. \emph{Left:} normal ordering with $m_{\rm light}=10$~meV (solid), compared with the massless case (black) and with three degenerate 50~meV states (green). Dashed lines include only $k<0.15$~Mpc$^{-1}$ and show where non-linear scales start to matter. \emph{Right:} normal (solid) versus inverted (dashed) ordering for $m_{\rm light}=1$~meV.}
\label{fig:spectra_massive}
\end{figure*}

Figure~\ref{fig:spectra_massive} shows the spectra of the number-density temperature $\Theta_n$ for each eigenstate. For NO with $m_{\rm light}=10$~meV, the heaviest eigenstate has $\ell(\ell+1)C_\ell/2\pi\simeq5\times10^{-4}$ at $\ell=2$, i.e.\ number-density fluctuations $\delta_n=3\Theta_n$ of several per cent on the largest scales. This is six orders of magnitude in power above the massless case. The order of magnitude is consistent with previous linear calculations~\cite{Hannestad:2009xu,Tully:2021key,Zimmer:2024}, which report amplifications of more than a hundred for $m=10$~meV (we find $\simeq200$ in rms amplitude at $\ell=2$) and temperature anisotropies of up to several per cent for the heaviest states; we have not attempted a curve-by-curve comparison, which would require matching the momentum weighting and normalisation conventions of those works. The amplification falls steeply with $\ell$, and above $\ell\sim100$ all spectra return to the primordial, massless-like plateau. The amplitude at low $\ell$ grows steeply with the mass: from $m=1$ to $m=10$~meV the quadrupole increases by more than three orders of magnitude. The three eigenstates therefore produce three very different maps, and in the IO the two heavy, nearly degenerate states are almost indistinguishable while the light one carries a nearly primordial spectrum.

Two caveats matter for what follows. First, the large-scale amplification comes from late-time potentials at comparatively small distances, so a given multipole probes much larger wavenumbers than for photons, $k\sim\ell/D$. The dashed lines in Fig.~\ref{fig:spectra_massive} show the spectra computed with only $k<0.15$~Mpc$^{-1}$. Requiring a difference below $10\%$, linear theory is reliable up to $\ell_{\rm lin}\simeq7$ for $m\simeq50$~meV, $\ell_{\rm lin}\simeq26$ for 13~meV and $\ell_{\rm lin}\simeq37$ for 10~meV. Beyond these multipoles, non-linear clustering and the deflection of slow neutrinos by individual haloes, including the Milky Way~\cite{Elbers:2023mdr,Ringwald:2004np}, must be modelled with simulations. We restrict our forecasts to $\ell\le\ell_{\rm lin}(m_i)$ for each eigenstate. Second, unlike the massless case, the massive maps are almost uncorrelated with the CMB: $\rho^{\nu_iT}_2$ ranges from $-0.1$ for the heaviest eigenstate to $-0.3$ for $m\simeq1$--$10$~meV, because they are sourced by a different set of potentials. They are, however, strongly correlated with one another, and we include all $\nu_i\nu_j$ cross-spectra.

\subsection{Forecasts}

We forecast the constraints on $\Lambda$CDM plus the lightest neutrino mass $m_{\rm light}$, with the mass splittings fixed to their best-fit values~\cite{Esteban:2020cvm}. The fiducial value is $m_{\rm light}=10$~meV. The ideal observatory provides three maps, one per eigenstate, each used up to its own $\ell_{\rm lin}$. All cross-spectra between the eigenstates and with the CMB $T$ and $E$ fields are included. For the CMB we add, at $\ell>40$, the full-$\ell$ Fisher matrix of unlensed $TT$, $TE$, $EE$ computed with \textsc{class} for the same massive cosmology. The CMB alone constrains $m_{\rm light}$ only through the early-ISW and background effects, since we neglect lensing.

\begin{table*}
\caption{Forecast $1\sigma$ errors for $\Lambda$CDM$+m_{\rm light}$ with fiducial $m_{\rm light}=10$~meV and fixed mass splittings. The \CnB\ maps of the three eigenstates are used up to their linear-theory limit $\ell_{\rm lin}$. The CMB is unlensed. $H_0$ in km\,s$^{-1}$\,Mpc$^{-1}$.}
\label{tab:massive}
\begin{ruledtabular}
\begin{tabular}{lccccccc}
 & $10^4\sigma(\omega_b)$ & $10^3\sigma(\omega_c)$ & $\sigma(H_0)$ & $10^3\sigma(\ln10^{10}A_s)$ & $10^3\sigma(n_s)$ & $10^3\sigma(\tau_{\rm reio})$ & $\sigma(m_{\rm light})$ [meV]\\
\hline
\multicolumn{8}{l}{\emph{Normal ordering}, $\ell_{\rm lin}=(37,26,7)$ for $(\nu_1,\nu_2,\nu_3)$}\\
\CnB\ alone & 631 & 139 & 82 & 515 & 400 & -- & 0.18\\
Planck-like & 1.1 & 1.0 & 5.7 & 6.4 & 2.7 & 3.0 & 345\\
Planck-like $+$ \CnB & 0.94 & 0.78 & 0.35 & 5.6 & 2.4 & 2.8 & 0.078\\
CMB-CV & 0.27 & 0.52 & 1.9 & 3.4 & 1.6 & 1.6 & 111\\
CMB-CV $+$ \CnB & 0.26 & 0.48 & 0.18 & 3.3 & 1.4 & 1.6 & 0.077\\
\hline
\multicolumn{8}{l}{\emph{Inverted ordering}, $\ell_{\rm lin}=(7,7,37)$ for $(\nu_1,\nu_2,\nu_3)$}\\
\CnB\ alone & 2388 & 722 & 195 & 5451 & 1296 & -- & 0.62\\
Planck-like & 1.1 & 1.0 & 5.5 & 6.4 & 2.7 & 3.0 & 459\\
Planck-like $+$ \CnB & 1.0 & 0.92 & 0.40 & 5.8 & 2.6 & 2.8 & 0.19\\
CMB-CV & 0.27 & 0.52 & 1.8 & 3.4 & 1.6 & 1.6 & 152\\
CMB-CV $+$ \CnB & 0.26 & 0.50 & 0.19 & 3.3 & 1.5 & 1.6 & 0.18\\
\end{tabular}
\end{ruledtabular}
\end{table*}
The results are summarised in Table~\ref{tab:massive} and are strikingly different from the massless case. Because the low-$\ell$ amplitude of each eigenstate depends so steeply on its mass ($\partial\ln C_\ell/\partial m\simeq0.3$~meV$^{-1}$ for $\nu_1$ at $m_1=10$~meV), even the handful of linear multipoles available measures $m_{\rm light}$ with $\sigma(m_{\rm light})\simeq0.19$~meV in the NO and $0.62$~meV in the IO from the \CnB\ alone. Combining with the CMB, which fixes $A_s$ and the background, gives $0.08$~meV (NO) and $0.2$~meV (IO). The information comes almost entirely from the lightest eigenstate(s). In the NO, $\nu_1$ alone gives $0.26$~meV and $\nu_2$ alone $0.52$~meV, while $\nu_3$, limited to $\ell\le7$ and with a mass dominated by the atmospheric splitting, gives only $26$~meV. The neutrino mass ordering is read off directly from the maps: in the IO two of the three eigenstate maps are amplified by six orders of magnitude, and in the NO only one is.

The \CnB\ maps also constrain the late-time expansion and growth. In the unlensed CMB, $H_0$ is degenerate with $m_\nu$ (the angular-diameter distance degeneracy), giving $\sigma(H_0)\simeq5.7$~km\,s$^{-1}$\,Mpc$^{-1}$ for Planck-like data. Once the eigenstate maps fix the masses, this drops to $0.35$~km\,s$^{-1}$\,Mpc$^{-1}$. That is \emph{better} than the Planck-like constraint for the same massive fiducial with $m_{\rm light}$ and $\xi$ held fixed ($0.44$~km\,s$^{-1}$\,Mpc$^{-1}$). The reason is that the amplified anisotropies depend directly on the distance a slow neutrino travels and on the depth of the potentials it crosses at $z\lesssim100$. The \CnB\ thus acts as a low-redshift geometric and growth probe.

\paragraph{Unresolved capture lines.} Resolving the three capture lines requires an energy resolution of $\simeq3$~meV in the NO and $\lesssim1$~meV for the heavy IO pair. If the lines are not resolved, the observable is a rate-weighted map, $a^{\rm cap}_{\ell m}=\sum_iw_ia^{(i)}_{\ell m}$, with $U_{ei}$ the elements of the leptonic mixing (PMNS) matrix, $w_i\propto|U_{ei}|^2\simeq(0.68,0.30,0.02)$ for a non-relativistic, unclustered population, and $C^{\rm cap}_\ell=\sum_{ij}w_iw_jC^{ij}_\ell$. We conservatively use each combined map only up to the smallest $\ell_{\rm lin}$ of its components. With Planck-like CMB data we find $\sigma(m_{\rm light})=0.08$~meV (three resolved lines), $0.32$~meV (two lines, $\nu_1+\nu_2$ and $\nu_3$) and $0.9$~meV (a single unresolved map) in the NO. The corresponding IO values are $0.20$, $0.22$ and $23$~meV. The single unresolved map alone constrains $m_{\rm light}$ only in combination with the CMB, which fixes the amplitude.

\paragraph{Gravity versus spectroscopy.} It is worth separating what the anisotropies measure from what the detection method measures. The sensitivity discussed here is gravitational: it comes from the steep dependence of the late-time amplification on $m_i/T_{\nu0}$, and would be available to any detector able to map neutrino directions. Capture on tritium, however, is also spectroscopy. A detector that resolves the three lines, as our forecast assumes, measures the masses directly from the electron energies, without any reference to the anisotropies. With $N$ captures in a line and an energy resolution $\sigma_E$, the line centroid is known to roughly $\sigma_E/\sqrt N$. For $\sigma_E\simeq3$~meV and the $10^3$--$10^7$ events needed for the maps, this is $\lesssim0.1$~meV in the statistical limit, before the uncertainty on the absolute energy scale, which is the hard part experimentally. An observatory capable of the measurement described here would therefore, in all likelihood, already know the masses from the line energies, free of the local-clustering systematic. The anisotropies are not the most economical route to the neutrino masses. Their value is that they are independent: they are a gravity-based determination of $m_i/T_{\nu0}$ which, compared with the kinematic masses, tests the neutrino temperature and momentum distribution, is sensitive to decays and non-standard interactions along the line of sight, and feeds back into cosmology by breaking the $H_0$--$m_\nu$ degeneracy of the CMB.

\paragraph{The ordering as a model comparison.} Distinguishing the orderings is a comparison between discrete models. With resolved lines, the line energies alone already decide it. For a single unresolved map, we estimate the discriminating power from the Gaussian full-sky likelihood ratio, $2\Delta\ln{\cal L}=\sum_\ell(2\ell+1)[{\rm Tr}\,M_\ell-\ln\det M_\ell-p_\ell]$ with $M_\ell=(C^{\rm alt}_\ell)^{-1}C^{\rm true}_\ell$ and $p_\ell$ the number of maps, minimised over $m_{\rm light}$ of the alternative model on our grid ($6$--$14$~meV) with the other parameters fixed. If the NO is true, the best IO model on this restricted grid gives $2\Delta\ln{\cal L}\simeq80$ already with $\ell\le5$. Since enlarging the space of the alternative hypothesis can only lower the minimum, this is an upper bound on the global expected discrimination, and it does not translate directly into a significance. The reverse comparison is not robust, because a quasi-degenerate NO with $m_{\rm light}\simeq50$~meV can mimic the IO amplitudes. A complete analysis should scan the full $m_{\rm light}$ range and calibrate the significance with simulations.

\paragraph{A symmetry to keep in mind.} At fixed potentials and background, writing $q=T_{\nu0}y$ shows that both $v$ and the gravitational source of the maps depend only on $m_i/T_{\nu0}$. The absolute mass measured by the anisotropies therefore assumes the standard $T_{\nu0}=(4/11)^{1/3}T_{\gamma0}$, a prior that the capture monopole and the cosmological back-reaction would test.

These forecasts carry three important qualifications. They are computed at a single fiducial mass, $m_{\rm light}=10$~meV: the quoted errors are precisions around that value, not a sensitivity threshold, and they cannot be extrapolated to a much lighter state, whose anisotropies are far less amplified (a factor $12$ at $1$~meV against $4\times10^4$ at $10$~meV for the quadrupole). Second, the mass dependence is strongly non-linear: forward and backward differences of $\ln C_\ell$ over $\pm4$~meV differ by up to $60\%$. Reducing the step to $2$, $1$ and $0.5$~meV, the central derivative converges ($\partial\ln C^{\nu_1}_2/\partial m=0.33$, $0.31$, $0.31$, $0.31$~meV$^{-1}$), and $\sigma(m_{\rm light})$ from the \CnB\ alone goes from $0.185$ to $0.171$~meV, and from $0.080$ to $0.086$~meV with Planck-like data. The forecast is therefore stable to $10\%$. Third, and more fundamentally, they rely on an exact theoretical prediction of the low-$\ell$ amplitude. In reality the local overdensity and anisotropy induced by the Milky Way and the Local Group~\cite{Ringwald:2004np,Elbers:2023mdr}, and the uncertainty in the local gravitational potential, would have to be modelled at the per-cent level. Since $\partial\ln C_\ell/\partial m\simeq0.3$~meV$^{-1}$, an unmodelled $2.4\%$ change in the local amplitude would mimic a $0.08$~meV mass shift, and the $10\%$ linearity criterion used for $\ell_{\rm lin}$ does not guarantee that precision. A realistic analysis would add local amplitude templates and marginalise over them, calibrated on constrained simulations of the local Universe~\cite{Elbers:2023mdr} and on perturbative-plus-simulation treatments~\cite{Zimmer:2024}; the local field may also be anisotropic and correlated with the signal. We expect this to degrade the mass constraints considerably, but not to remove the qualitative conclusion: the massive \CnB\ sky is a calorimeter of the individual neutrino masses.

\section{The low quadrupole}
\label{sec:quadrupole}

The low CMB temperature quadrupole, together with the quadrupole--octupole alignment and the hemispherical asymmetry, is among the most debated large-angle anomalies of the CMB~\cite{Planck:2019evm}. Explanations range from a statistical fluctuation, to foreground or systematic residuals, to a primordial suppression of power on the largest scales. Here we ask what a \CnB\ map could add. For massless neutrinos $\rho^{\nu T}_2=0.997$: the two quadrupoles probe the same wavenumbers ($k\simeq1.6\times10^{-4}$--$1.3\times10^{-3}$~Mpc$^{-1}$, 16--84\% of $C_2$). For Gaussian fields, $\langle a^\nu_{2m}|a^T_{2m}\rangle=(C_2^{\nu T}/C_2^{TT})\,a^T_{2m}$: the \CnB\ quadrupole is predicted from the CMB map with a residual variance of only $1-\rho^2\simeq0.5\%$ of $C_2^{\nu\nu}$, i.e.\ $7\%$ in rms amplitude. This is a sharp test of a \emph{non-cosmological} origin of the low quadrupole and of the alignments: foregrounds, systematics or local effects acting on photons would not be reproduced in the \CnB. 

A measured \CnB\ quadrupole in disagreement with this conditional prediction would test, jointly, a selective contamination of the photons, the transfer model and the model of the neutrino map; agreement would favour a common origin. Claims about alignments would require including the octupole and defining the estimator.

Conversely, the massless \CnB\ cannot distinguish a primordial suppression of power from a statistical fluctuation, because both act on the same realisation. A sharp cutoff ${\cal P}_{\cal R}\propto1-e^{-(k/k_c)^{3.35}}$ with $k_c=3\times10^{-4}$~Mpc$^{-1}$ lowers $C_2^{TT}$ and $C_2^{\nu_0}$ by the same factor ($0.60$ and $0.59$). Quantitatively, for $k_c=3\times10^{-4}$~Mpc$^{-1}$ the expected discriminating power between the cutoff and $\Lambda$CDM, $2D_{\rm KL}=\sum_\ell(2\ell+1)[{\rm Tr}\,M_\ell-\ln\det M_\ell-p_\ell]$ with $M_\ell=(C^{\Lambda{\rm CDM}}_\ell)^{-1}C^{\rm cut}_\ell$ and $p_\ell$ the number of fields, is $0.54$ from the $T$ quadrupole alone and $0.94$ from $T$ at $2\le\ell\le30$. Including the \CnB\ with the full joint covariance raises these only to $0.68$ and $1.16$. 

Massive eigenstates have their last-scattering surface at 2--6~Gpc. Their quadrupoles are nearly uncorrelated with the CMB ($\rho^{\nu_iT}_2\simeq-0.1$ to $-0.3$) and are sourced by much smaller scales ($k\sim2\times10^{-3}$--$2\times10^{-2}$~Mpc$^{-1}$), so the same cutoff leaves them unchanged. The only exception is the lightest eigenstate for $m_{\rm light}\simeq1$~meV, whose quadrupole is suppressed by $6\%$, far below its cosmic variance ($\sqrt{2/5}\simeq63\%$). Eigenstates of different mass would in principle provide a tomography of the largest-scale power. In practice cosmic variance prevents the \CnB\ from settling whether the low quadrupole is a primordial feature, but it can establish whether it is cosmological at all.

\section{Neutrino physics and nucleosynthesis}
\label{sec:nuphys}

The \CnB\ decouples at $T\simeq1$--$2$~MeV. This is just before the neutron-to-proton ratio freezes out ($T\simeq0.7$~MeV) and nucleosynthesis begins. It is natural to ask whether the \CnB\ can probe the parameters that control neutrino decoupling and BBN: the neutrino temperature, the primordial helium fraction $Y_p$, the neutron lifetime $\tau_n$, a lepton asymmetry, and the adiabaticity of the neutrino sector. The answer is different for the monopole and for the anisotropies, and different again for massless and massive states.

\subsection{Neutrino temperature and decoupling}

After decoupling, the anisotropies evolve only under gravity. The massless spectra are insensitive to the details of decoupling except through $\neff$. The neutrino temperature $T_\nu/T_\gamma=(4/11)^{1/3}$, and the small non-thermal distortions that lift $\neff$ from $3$ to $3.044$, are monopole quantities. In a capture experiment they would appear in the number density and energy spectrum of the captured neutrinos, not in their angular distribution. For massive eigenstates the situation is different. The momentum distribution sets the redshift at which each state becomes non-relativistic, the distance $D_q$ it has travelled and the amplification factor $\epsilon^2/q^2$ in Eq.~\eqref{eq:los}. A distortion of $f_0$ therefore changes the \emph{shape and amplitude} of the massive spectra, and it is partially degenerate with the mass. We quantify this degeneracy below for the case of a chemical potential.

\subsection{Primordial helium and the neutron lifetime}

Neither $Y_p$ nor $\tau_n$ enters the \CnB\ anisotropies: the neutrinos do not scatter off the free electrons whose abundance $Y_p$ controls. In the CMB, by contrast, $Y_p$ sets the free-electron density at recombination and hence the Silk damping scale. It is therefore strongly degenerate with $\neff$, which changes the expansion rate at the same epoch. As shown in Sec.~\ref{sec:massless}, the \CnB\ measures $z_{\rm eq}$ through the radiation-era ISW without any reference to $Y_p$, and so it can break this degeneracy.

\begin{table*}
\caption{Forecasts for the parameters of Sec.~\ref{sec:nuphys} (massless neutrinos, all cross-spectra included, sparse-$\ell$ band-weighted evaluation). $Y_p$ is varied independently of BBN. $\sigma(\tau_n)$ is the neutron-lifetime error equivalent to $\sigma(Y_p)$ via $\partial Y_p/\partial\tau_n\simeq2.05\times10^{-4}$~s$^{-1}$, assuming standard BBN. $\beta_{\rm NID}={\cal P}_{\delta_\nu}/{\cal P}_{\cal R}$ is the power ratio of an uncorrelated NID mode, defined through the initial synchronous-gauge neutrino density contrast $\delta_\nu$ of the compensated mode; $f_{\rm NID}$ is the amplitude of a fully correlated mode ($\delta_\nu=f_{\rm NID}{\cal R}$). In terms of the physical entropy ${\cal S}_{\nu\gamma}=1.27\,\delta_\nu$, multiply $\beta_{\rm NID}$ by $1.61$ and $f_{\rm NID}$ by $1.27$. The NID forecasts marginalise over $\Lambda$CDM$+\neff$.}
\label{tab:nuphys}
\begin{ruledtabular}
\begin{tabular}{lcccccc}
 & \multicolumn{2}{c}{$\Lambda$CDM$+\neff+Y_p$} & \multicolumn{2}{c}{$\Lambda$CDM$+Y_p$} & \multicolumn{2}{c}{$\Lambda$CDM$+\neff+$NID}\\
 & $10^3\sigma(Y_p)$ & $\sigma(\neff)$ & $10^3\sigma(Y_p)$ & $\sigma(\tau_n)$ [s] & $10^3\sigma(\beta_{\rm NID})$ & $10^3\sigma(f_{\rm NID})$\\
\hline
Planck-like & 11 & 0.21 & 7.7 & 38 & 41 & 23\\
Planck-like $+$ \CnB & 8.3 & 0.16 & 3.3 & 16 & 1.4 & 6.4\\
CMB-CV & 3.8 & 0.065 & 2.5 & 12 & 17 & 10\\
CMB-CV $+$ \CnB & 3.5 & 0.058 & 1.5 & 7.4 & 1.4 & 4.6\\
\end{tabular}
\end{ruledtabular}
\end{table*}

Table~\ref{tab:nuphys} quantifies this. When $Y_p$ and $\neff$ are both free, adding the \CnB\ to Planck-like data reduces $\sigma(Y_p)$ from $0.011$ to $0.0083$ and $\sigma(\neff)$ from $0.21$ to $0.16$. With $\neff$ fixed, the \CnB\ more than halves $\sigma(Y_p)$ (from $0.0077$ to $0.0033$), mostly by breaking the $Y_p$--$n_s$--$A_s e^{-2\tau_{\rm reio}}$ degeneracies of the damping tail. The \CnB\ alone gives no information on $Y_p$ ($\sigma\simeq8$), as expected. Within standard BBN, approximately $Y_p\propto\tau_n^{0.73}$, so the current $\sim9$~s tension between beam and bottle measurements of the neutron lifetime corresponds to $\Delta Y_p\simeq1.8\times10^{-3}$. A cosmic-variance-limited CMB combined with the \CnB\ reaches $\sigma(Y_p)=1.5\times10^{-3}$, i.e.\ a precision on $\tau_n$ equivalent to $\sigma(\tau_n)\simeq7$~s (for fixed $\neff$, $\omega_b$ marginalised, standard BBN), comparable to the tension; a $9$~s separation would then be a $\simeq1.2\sigma$ effect. The CMB alone gives $12$~s. The \CnB\ thus brings a purely cosmological determination of $\tau_n$ close to the level of the laboratory discrepancy, although not decisively beyond it. The neutron lifetime enters only through $Y_p$, so non-standard neutron decay channels (e.g.\ into a dark sector) would be probed only insofar as they change $Y_p$.

\subsection{Lepton asymmetry}

A neutrino chemical potential $\xi=\mu_\nu/T_\nu$ is currently constrained only through two effects. Its contribution to the radiation density is quadratic, $\Delta\neff=\frac{15}{7}\big[2(\xi/\pi)^2+(\xi/\pi)^4\big]$ per species. Its effect on the $n/p$ ratio during BBN is linear in $\xi_e$ ($\Delta Y_p\simeq-0.24\,\xi_e$ for small $\xi_e$). The \CnB\ would add two independent handles.

\paragraph{The monopole.} Capture on tritium is sensitive to $\nu_e$ and not to $\bar\nu_e$. The capture rate is proportional to $n_{\nu_e}\propto\int dq\,q^2[e^{q/T_\nu-\xi_e}+1]^{-1}$, which for small $\xi_e$ gives $\Delta n_{\nu_e}/n_{\nu_e}\simeq(\pi^2/9\zeta_3)\,\xi_e\simeq0.91\,\xi_e$. This is \emph{linear} in $\xi_e$ and determines its sign, but only for Dirac neutrinos, for which only the left-helicity population, originating from $\nu_e$ with $f(q,\xi)$, is captured. For Majorana neutrinos in the non-relativistic limit, both helicity populations are captured, with distributions $f(q,\xi)$ and $f(q,-\xi)$. The linear term then cancels in their sum as $v\to0$, and away from that limit the helicity weights $1-hv$ (helicity $h=\pm1$, velocity $v$ in units of $c$) must be kept~\cite{Long:2014zva}. Note also that if BBN consistency is imposed, $Y_p(\xi_e)$ reintroduces a linear response of the CMB to $\xi_e$. Combined with the BBN measurement of $Y_p$, it would give a direct consistency test of the lepton sector at $t\sim1$~s. Since flavour oscillations equilibrate the asymmetries before BBN, a single $\xi$ is expected for all flavours.

\paragraph{The anisotropies.} For massless neutrinos a uniform $\xi$ leaves $\Theta$ independent of $q$, so $\delta_n=3\Theta$ is unchanged: the anisotropies feel $\xi$ only through $\neff$. For massive eigenstates, $\xi>0$ shifts the momentum distribution to higher $q$. This delays the non-relativistic transition and reduces the amplification. The effect mimics a smaller mass, but with a different $\ell$ dependence.

We added $\xi$ (common to all eigenstates, fiducial $\xi=0$) to the massive forecasts of Sec.~\ref{sec:massive}. Only the captured neutrinos carry a linear dependence on $\xi$: the potentials, the CMB and $\neff$ depend on $\xi^2$ and do not contribute at $\xi=0$. The result is weak. In the NO, the \CnB\ alone gives $\sigma(\xi)\simeq4$, and Planck-like CMB plus \CnB\ gives $\sigma(\xi)=0.39$ ($0.77$ in the IO). This is far from the BBN sensitivity, $|\xi_e|\lesssim{\rm few}\times10^{-2}$. More interesting is the interplay with the mass. For a single eigenstate, $\xi$ and $m$ are almost perfectly degenerate: with $\nu_1$ alone, $\sigma(m_{\rm light})$ grows from $\simeq0.3$~meV to $3.0$~meV when $\xi$ is freed. With all three eigenstates, which share $\xi$ but differ in mass, the degeneracy is broken. In that case $\sigma(m_{\rm light})$ only degrades from $0.078$ to $0.088$~meV (NO) and from $0.19$ to $0.38$~meV (IO). The mass forecasts of Table~\ref{tab:massive} are therefore robust to an unknown lepton asymmetry, but only because the eigenstates are resolved. A realistic analysis would also combine the anisotropies with the monopole, which constrains $\xi_e$ linearly.

\subsection{Dirac versus Majorana}

For standard relic populations with vanishing chemical potential, the Majorana capture rate approaches twice the Dirac rate in the non-relativistic limit~\cite{Long:2014zva}: for a single eigenstate $\Gamma_{\rm M}/\Gamma_{\rm D}=2/(1+\langle v\rangle)$, i.e.\ $1.02$, $1.11$, $1.39$ and $1.98$ for $m=0.1$, $0.3$, $1$ and $51$~meV. The gravitational number-density maps are identical, while the capture maps can differ through helicity weighting. Combining the anisotropy maps with the monopole would separate the two effects: the maps fix the masses and the clustering, and the rate then measures the Majorana/Dirac factor together with $\xi_e$ and the local overdensity.

\subsection{Neutrino density isocurvature}

If the lepton asymmetry, or more generally the neutrino-to-photon ratio, fluctuates in space, the initial conditions contain a neutrino density isocurvature (NID) mode~\cite{Bucher:1999re}. The CMB sees it only indirectly, through the gravitational potentials it generates and the initial photon perturbations required by $\delta\rho_{\rm tot}=0$. The \CnB\ sees it directly, in its own initial monopole. We computed the NID transfer functions with \textsc{class} and evolved them with Eq.~\eqref{eq:los}. On large scales the NID \CnB\ and CMB maps are almost perfectly \emph{anti}-correlated ($\rho^{\nu T}_2=-0.999$), whereas the adiabatic ones are almost perfectly correlated ($+0.997$). The ratio of the two maps at low $\ell$ therefore measures the isocurvature fraction without cosmic variance.

We use the NID normalisation of \textsc{class} and \textsc{camb}: the unit mode has an initial neutrino density contrast $\delta_\nu=1$ in synchronous gauge, compensated by the photons ($R_\gamma\delta_\gamma+R_\nu\delta_\nu=0$, $R_i=\rho_i/(\rho_\gamma+\rho_\nu)$, with $\rho_i$ and $\delta_i$ the energy density and density contrast of species $i$). We verified directly on the \textsc{class} output that this corresponds to ${\cal S}_{\nu\gamma}\equiv3(\zeta_\nu-\zeta_\gamma)=\frac34(\delta_\nu-\delta_\gamma)=3/(4R_\gamma)=1.27$, where $\zeta_i$ is the curvature perturbation on uniform-density slices of species $i$. We take the same pivot ($k_*=0.05$~Mpc$^{-1}$) and tilt as the adiabatic mode, and define $\beta_{\rm NID}={\cal P}_{\delta_\nu}/{\cal P}_{\cal R}$. In terms of the physical entropy perturbation, ${\cal P}_{{\cal S}_{\nu\gamma}}/{\cal P}_{\cal R}=1.61\,\beta_{\rm NID}$; in the convention of Ref.~\cite{Planck:2018jri} the primordial fraction is $\beta/(1+\beta)$, once the same initial field is used in the numerator. With an uncorrelated NID mode added to $\Lambda$CDM$+\neff$, Planck-like CMB data give $\sigma(\beta_{\rm NID})=0.041$ and a cosmic-variance-limited CMB $0.017$. Adding the \CnB\ gives $\sigma(\beta_{\rm NID})=1.4\times10^{-3}$, an improvement by a factor $29$ (Planck-like) or $12$ (CMB-CV). For a fully correlated mode the gain is a factor $3.6$ for Planck-like data ($\sigma(f_{\rm NID})$ from $0.023$ to $0.0064$) and $2.2$ for CMB-CV (from $0.010$ to $0.0046$). These are four distinct comparisons, all marginalised over $\Lambda$CDM$+\neff$ and using $2\le\ell\le2500$.

\begin{figure*}
\centering
\includegraphics[width=0.95\textwidth]{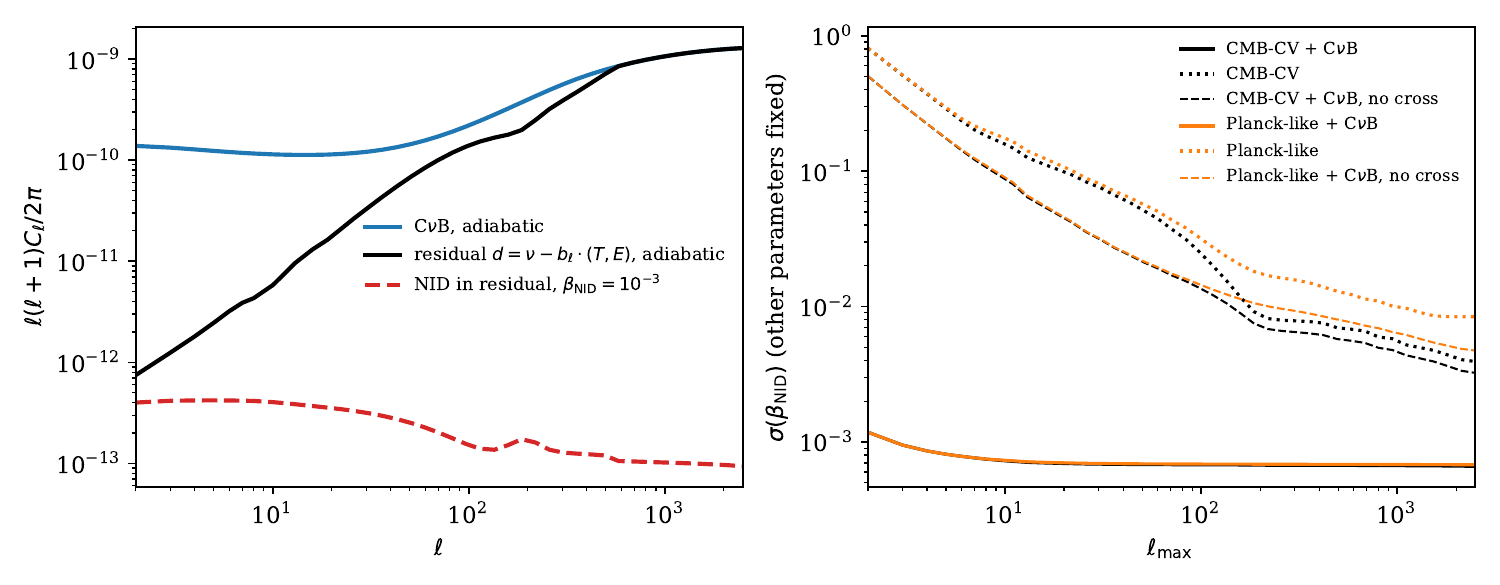}
\caption{\emph{Left:} adiabatic \CnB\ spectrum (blue), adiabatic power left in the optimal residual map $d=\nu-\bm b_\ell\cdot(T,E)$ (black), and the NID contribution to the residual for $\beta_{\rm NID}=10^{-3}$ (red). \emph{Right:} $\sigma(\beta_{\rm NID})$ at fixed cosmology as a function of $\ell_{\max}$, for the CMB alone (dotted), CMB$+$\CnB\ with (solid) and without (dashed) the cross-correlation.}
\label{fig:nid}
\end{figure*}

The origin of the gain is shown in Fig.~\ref{fig:nid}. With $T$ and $E$ as tracers, the optimal adiabatic-free combination is $d_{\ell m}=a^\nu_{\ell m}-\bm b_\ell\cdot(a^T_{\ell m},a^E_{\ell m})$, with $\bm b_\ell=C^{\nu X}_\ell(C^{XY}_\ell)^{-1}$ ($X,Y\in\{T,E\}$), the Schur complement of the $T,E$ block. Its adiabatic power is only $0.5\%$ of $C_\ell^{\nu\nu}$ at $\ell=2$ and $5\%$ at $\ell=10$. The NID mode, which is anti-correlated between the two maps, survives in $d$ with three times its power in the \CnB\ alone. As a result, the information saturates already at $\ell_{\max}\simeq10$--$50$ (right panel): the measurement relies on the largest scales and on the near-perfect adiabatic correlation, and it is insensitive to the noise level of the CMB. Neglecting the cross-correlation would give $\sigma(\beta_{\rm NID})\simeq5\times10^{-3}$ instead of $7\times10^{-4}$ at fixed cosmology. The result is numerically robust: $1-(\rho^{\nu T}_2)^2$, which sets the residual, is stable to $4\%$ across all our numerical settings, and the NID error changes by $<10\%$ between our original and converged calculations.

Since $\beta_{\rm NID}=0$ lies on the physical boundary, the Fisher error is only indicative. We therefore computed the expected 95\% upper limit with the exact full-sky likelihood, using 200 Wishart realisations of the $T,E,\nu$ spectra at $\ell\le100$ with a fiducial $\beta_{\rm NID}=0$, a flat prior $\beta_{\rm NID}\ge0$ and the other parameters fixed. The median expected limit is $\beta_{\rm NID}<1.9\times10^{-3}$ (16--84\% range $1.2$--$2.7\times10^{-3}$), for both Planck-like and cosmic-variance-limited CMB, or $3.1\times10^{-3}$ on ${\cal P}_{{\cal S}_{\nu\gamma}}/{\cal P}_{\cal R}$. This conditional limit, at fixed cosmology and $\ell\le100$, must not be confused with the marginalised Fisher errors above; a marginalised 95\% limit would require combining the low-$\ell$ Wishart likelihood with the high-$\ell$ one while varying the parameters most correlated with $\beta$, which we leave for future work. The information comes overwhelmingly from the lowest multipoles: at fixed cosmology the quadrupole alone carries a third of it, $\ell\le5$ about $70\%$ and $\ell\le20$ about $96\%$. With a finite number of captures, the neutrino shot noise ($N_\ell^\Theta=4\pi/9N_{\rm ev}$) adds directly to the residual: keeping the error within $10\%$ of the ideal value requires $\sim3\times10^{13}$ directional events.

\paragraph{How light must the neutrino be?} All the results above assume a massless eigenstate. To quantify how the gain degrades with mass, we computed the adiabatic and NID transfer functions of the lightest eigenstate $\nu_1$ (normal ordering) for $m_1=0.1$, $0.3$, $1$, $3$ and $10$~meV, and repeated the fixed-cosmology Fisher analysis for $2\le\ell\le40$ (Table~\ref{tab:nidmass}). For $m_1=0.1$~meV the map is indistinguishable from the massless one. For $m_1=0.3$~meV the adiabatic quadrupole correlation has already dropped to $0.89$ and the error grows by $20\%$. For $m_1=1$~meV the low-$\ell$ spectrum is amplified twelvefold by late-time potentials, the correlation with the CMB changes sign ($\rho^{\nu T}_2=-0.29$), and the error is $35$ times larger: this is worse than the full-$\ell$ CMB alone at fixed cosmology ($\sigma=0.004$). For $m_1\ge3$~meV the map adds nothing. Using all three eigenstate maps does not help, since the heavier states are even less correlated with the primordial field. The NID sensitivity is therefore retained up to $m_1=0.3$~meV and sharply lost by $m_1=1$~meV; the transition lies between these two sampled masses. Adding the CMB at $\ell>40$ to the $1$~meV case gives $\sigma\simeq0.0040$, a $1\%$ gain over the CMB alone. Three qualifications apply. First, this test is at fixed cosmology and low multipoles: it measures the relative degradation, and a marginalised factor of twelve at $m_1=0.3$~meV has not been demonstrated. (The small differences from Fig.~\ref{fig:nid} at $\ell\le40$, $0.73$ versus $0.68\times10^{-3}$ with the \CnB\ and $0.065$ versus $0.062$ without, come from the massive-neutrino background of this run and its coarser $k$ grid; for $m_1=10$~meV the multipoles $37<\ell\le40$ lie slightly beyond $\ell_{\rm lin}$, with no effect on the result.) Second, Table~\ref{tab:nidmass} refers to the number-density contrast $\delta_n$. The capture rate of Dirac neutrinos carries the helicity weight $1+v$, giving $\delta_\Gamma=\langle(1+v)\Psi\rangle_n/(1+\langle v\rangle_n)$ (with $v=q/\epsilon$ the present velocity and $\langle X\rangle_n\equiv\int dq\,q^2f_0X/\int dq\,q^2f_0$), which differs from $\delta_n$ when $\Psi$ depends on momentum. For $m=0.1$, $0.3$ and $1$~meV, $\langle v\rangle_n=0.96$, $0.80$ and $0.44$, and the weight varies across the thermal population by $3\%$, $9\%$ and $12\%$ (rms); for Majorana neutrinos at $\xi=0$ the two helicities add up and the capture map coincides with $\delta_n$. Third, in the inverted ordering the light state carries only $|U_{e3}|^2\simeq2\%$ of the mixing weight (up to $\sim4\%$ of Dirac captures if it is relativistic and the others are slow). A similar, and for some observables stricter, condition applies to the massless forecasts of Secs.~\ref{sec:massless}, \ref{sec:ede}, \ref{sec:quadrupole} and \ref{sec:tensors}. For instance, at $m_1=0.3$~meV the residual of the \CnB\ quadrupole predicted from the CMB is already $46\%$ in rms, against $7\%$ in the massless limit, so the quadrupole test of Sec.~\ref{sec:quadrupole} requires $m_{\rm light}\lesssim0.1$~meV. The mass dependence of the EDE, tensor and parameter forecasts has not been computed.

\begin{table}
\caption{NID sensitivity of the number-density map $\delta_n$ as a function of the lightest mass (normal ordering, fixed cosmology, $2\le\ell\le40$, CMB-CV $T$ and $E$ plus the $\nu_1$ map). $\rho_2^{\nu T}$ is the adiabatic quadrupole correlation and $C_2^{\nu_1}/C_2^{\nu_0}$ the amplification of the adiabatic quadrupole relative to the massless case. For comparison, CMB-CV alone gives $\sigma(\beta_{\rm NID})=0.065$ over the same multipoles.}
\label{tab:nidmass}
\begin{ruledtabular}
\begin{tabular}{lccc}
$m_1$ [meV] & $\rho_2^{\nu T}$ & $C_2^{\nu_1}/C_2^{\nu_0}$ & $10^3\sigma(\beta_{\rm NID})$\\
\hline
0 & $0.997$ & 1 & 0.73\\
0.1 & $0.995$ & 0.96 & 0.67\\
0.3 & $0.89$ & 0.80 & 0.86\\
1 & $-0.29$ & 12 & 25\\
3 & $-0.40$ & $7\times10^2$ & 63\\
10 & $-0.25$ & $4\times10^4$ & 65\\
\end{tabular}
\end{ruledtabular}
\end{table}

\paragraph{Which physical scenarios produce NID?} The standard NID mode is a fluctuation of the total neutrino energy density at fixed total curvature. It arises, for instance, when a curvaton decays partly into a sector with a lepton asymmetry~\cite{DiValentino:2011sv,Gerlach:2026}. A pure fluctuation of the lepton asymmetry around $\bar\xi=0$, as could arise in Affleck--Dine-type scenarios~\cite{Affleck:1984fy}, is different. The total $\nu+\bar\nu$ energy density is even in $\xi$, $\delta(\Delta\neff)\simeq[60/(7\pi^2)]\bar\xi\,\delta\xi$ per species, so at $\bar\xi=0$ such a fluctuation changes the $\nu$ and $\bar\nu$ number densities in opposite directions without perturbing their total energy at linear order. At linear order this compensated lepton-number mode has no gravitational effect, and is thus invisible to the gravitational \CnB\ anisotropies computed here; if the electron asymmetry already fluctuates at BBN, however, it modulates $Y_p$ spatially and hence the CMB damping tail. The factor-30 gain derived above therefore does not apply to it. It could, however, be seen \emph{directly} in a capture map of Dirac neutrinos, which counts only the $\nu$ population, through $\delta n_\nu/n_\nu\simeq0.91\,\delta\xi$. This is a qualitatively new observable, which we leave to future work.

\section{Tensor modes}
\label{sec:tensors}

\subsection{The tensor \CnB\ spectrum}

Primordial gravitational waves, i.e.\ transverse-traceless metric perturbations $h_{ij}$ with dimensionless power spectrum ${\cal P}_{\cal T}=rA_s(k/k_*)^{n_t}$ (tensor-to-scalar ratio $r$, tensor tilt $n_t$), produce a tensor ISW effect, $\dot\Theta\supset-\frac12\dot h_{ij}n^in^j$, along every geodesic. The massless tensor transfer function is
\begin{equation}
\Theta^{(t)}_\ell(k)=-\frac12\sqrt{\frac{(\ell+2)!}{(\ell-2)!}}\int_{\tau_i}^{\tau_0}d\tau\,\dot h(k,\tau)\,\frac{j_\ell(k(\tau_0-\tau))}{k^2(\tau_0-\tau)^2} ,
\end{equation}
where $h(k,\tau)$ is the amplitude of each gravitational-wave polarisation, normalised to unity on superhorizon scales. This is the same as for the CMB temperature without the visibility function. We take $h(k,\tau)$ from the tensor module of \textsc{class}, which includes the damping of gravitational waves by neutrino anisotropic stress~\cite{Weinberg:2003ur}. We normalise the result by checking that our CMB tensor $TT$, computed in the same way but integrated from recombination, reproduces \textsc{class} to better than $1\%$ for $8\le\ell\le50$.

The difference from the CMB is qualitative (left panel of Fig.~\ref{fig:tensors}). In the CMB, gravitational waves that entered the horizon before recombination have decayed by the time photons start free-streaming, so the tensor $TT$ spectrum drops above $\ell\sim100$. Neutrinos free-stream from $z\sim10^{10}$ and collect the ISW of \emph{every} graviton that entered the horizon afterwards. For a scale-invariant spectrum the tensor \CnB\ spectrum therefore has a plateau, $\ell(\ell+1)C_\ell^{(t)}/2\pi\simeq7\times10^{-11}\,r$, extending in principle to $\ell\sim k_{\rm dec}\tau_0\sim10^8$, where $k_{\rm dec}$ is the wavenumber entering the horizon at neutrino decoupling. The scalar \CnB\ spectrum also reaches a plateau at $\ell\gtrsim2000$, set by the radiation-era decay of the potentials (Sec.~\ref{sec:massless}). The tensor-to-scalar ratio of the \CnB\ spectra, $x_\ell=C_\ell^{(t)}/(rC_\ell^{(s)})$, falls from $\simeq0.35$ at $\ell\sim80$ to an asymptotic value $x_\infty\simeq0.060$.

\subsection{Forecasts}

We add $r$ (defined at $k_*=0.05$~Mpc$^{-1}$, with ${\cal P}_{\cal T}$ summing both polarisations as in \textsc{class}; $n_t=0$, fiducial $r=0$) to $\Lambda$CDM$+\neff$. In Table~\ref{tab:tensors} the CMB includes the tensor contribution to temperature only; polarisation, and in particular $B$ modes, is not included. The \CnB\ alone, with $\ell\le2500$, gives $\sigma(r)=0.0085$ if all other parameters are fixed, but only $0.18$ after marginalisation. Its tensor signal is a smooth broad-band excess, degenerate with the amplitude and shape of the scalar spectrum. Once the CMB is included it is \emph{not} degenerate with $\neff$: fixing $\neff=3.044$ changes $\sigma(r)$ by less than $2\%$ for CMB-CV$+$\CnB\ ($0.0170$ instead of $0.0172$) and for Planck-like$+$\CnB, although for the \CnB\ alone it reduces $\sigma(r)$ from $0.18$ to $0.12$. Fixing $\neff$ also leaves the high-$\ell$ saturation discussed below unchanged. This is because $\neff$ rescales the scalar and tensor plateaus almost in proportion, through the radiation-era potential decay and the neutrino damping of gravitational waves respectively. Combined with the CMB, the degeneracy is broken. CMB-CV temperature and $E$ modes plus the \CnB\ give $\sigma(r)=0.017$, a factor $3.4$ better than the CMB alone ($0.059$), and Planck-like data plus the \CnB\ give $0.021$.

\begin{table}
\caption{Forecast $\sigma(r)$ for $n_t=0$, fiducial $r=0$, marginalised over $\Lambda$CDM$+\neff$ (unmarginalised in brackets). CMB tensor contributions are included in temperature only; no $B$ modes.}
\label{tab:tensors}
\begin{ruledtabular}
\begin{tabular}{lc}
 & $\sigma(r)$\\
\hline
\CnB\ ($\ell\le2500$) & 0.18 (0.0085)\\
Planck-like $TT,TE,EE$ & 0.073 (0.065)\\
Planck-like $+$ \CnB & 0.021 (0.0078)\\
CMB-CV $TT,TE,EE$ & 0.058 (0.056)\\
CMB-CV $+$ \CnB & 0.017 (0.0076)\\
\end{tabular}
\end{ruledtabular}
\end{table}

\subsection{Can the \CnB\ compete with $B$ modes?}

\begin{figure*}
\centering
\includegraphics[width=0.95\textwidth]{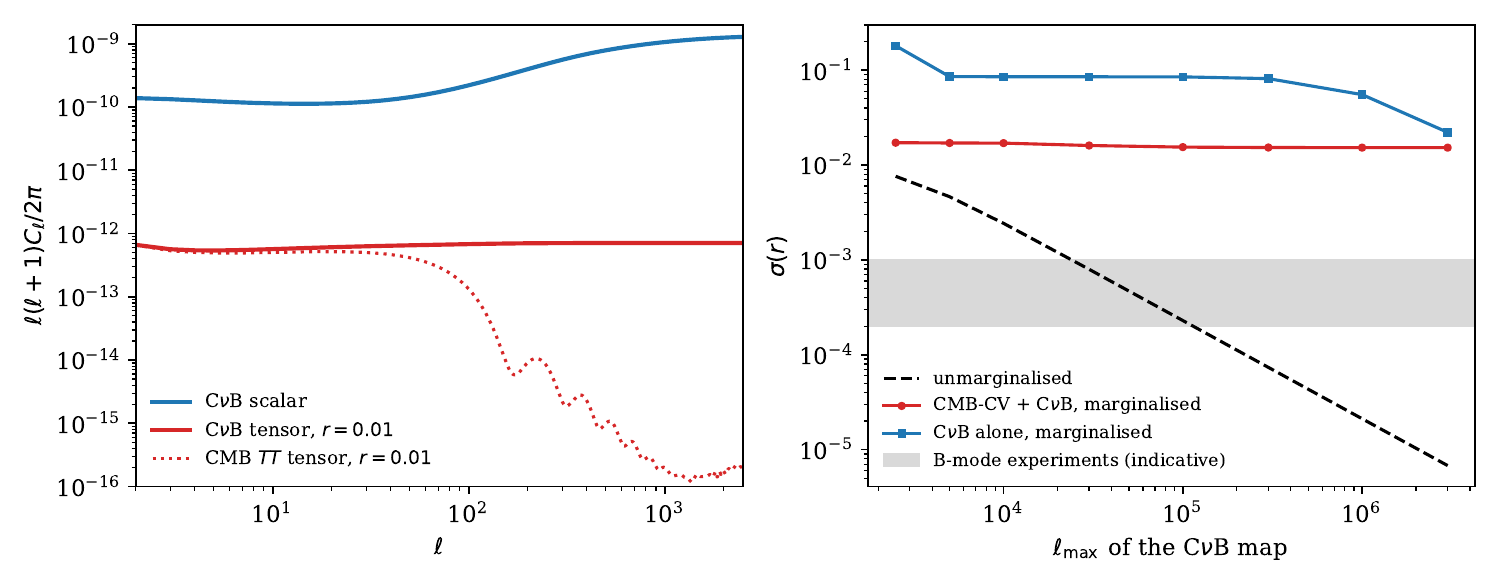}
\caption{\emph{Left:} scalar and tensor ($r=0.01$, $n_t=0$) \CnB\ spectra compared with the CMB tensor $TT$ spectrum. \emph{Right:} forecast $\sigma(r)$ as a function of the maximum multipole of the \CnB\ map. Beyond $\ell=2500$ the spectra are extrapolated on their radiation-era plateaus. The shaded band shows the range indicatively targeted by forthcoming $B$-mode experiments.}
\label{fig:tensors}
\end{figure*}

Since the tensor plateau extends to very high $\ell$, it is tempting to ask whether a map up to $\ell_{\max}\gg10^3$ could reach the $\sigma(r)\sim10^{-3}$--$10^{-4}$ targeted by $B$-mode experiments. If all other parameters were known, the answer would be yes. With $x_\ell\to x_\infty$ constant, the information grows as $\ell_{\max}^2$ and
\begin{equation}
\sigma(r)\simeq\frac{\sqrt2}{x_\infty\,\ell_{\max}}\simeq\frac{24}{\ell_{\max}} ,
\end{equation}
so $\ell_{\max}\sim3\times10^4$ would reach $\sigma(r)\sim10^{-3}$ (dashed line in Fig.~\ref{fig:tensors}). This is, however, an illusion. Deep in the plateau both the scalar and the tensor contributions are fixed multiples of the primordial power, $\ell^2C_\ell\simeq a_s{\cal P}_{\cal R}(\ell/\tau_0)+a_t{\cal P}_{\cal T}(\ell/\tau_0)$, with $\ell$-independent coefficients $a_s$ and $a_t$. The tensor term is then indistinguishable from a rescaling of the scalar amplitude, apart from a small difference in tilt. To quantify this we extended the Fisher matrix beyond $\ell=2500$. We assume that the logarithmic derivatives of $C_\ell^{(s)}$ with respect to all parameters keep their $\ell=2500$ values, add the appropriate $\ln k$ dependence for $n_s$ and the running $\alpha_s$, and combine with the full $\ell\le2500$ CMB-CV$+$\CnB\ Fisher matrix. With a prior $\sigma(\alpha_s)=10^{-3}$ on the running, the marginalised error of this extrapolation saturates at $\sigma(r)\simeq0.015$ for any $\ell_{\max}\gtrsim3\times10^4$, barely below the value $0.017$ obtained with $\ell\le2500$ (Fig.~\ref{fig:tensors}, right). The saturation value follows from
\begin{equation}
\sigma(r)\gtrsim\frac{\sigma(\ln a_s{\cal P}_{\cal R})}{x_\infty} ,
\end{equation}
where $\sigma(\ln a_s{\cal P}_{\cal R})\sim10^{-3}$ is the precision with which the scalar plateau can be predicted from lower multipoles and from the CMB. To compete with $B$ modes, the amplitude of the scalar \CnB\ plateau would have to be predicted to better than $\sim10^{-4}$. The only route would be an independent, cosmic-variance-free tracer of the same scalar modes at $k\sim1$--$100$~Mpc$^{-1}$, and no such tracer exists. For scale-invariant or red tensor spectra, high-$\ell$ \CnB\ maps are therefore not a route to $r$ (but see Sec.~\ref{sec:tensors}\,E for blue spectra).

\subsection{The role of the CMB--\CnB\ cross-correlation}

All the forecasts above include the full $T$--$E$--$\nu$ covariance. The cross-correlation improves $\sigma(r)$ by $\sim30\%$: from $0.025$ to $0.017$ for CMB-CV, and from $0.030$ to $0.021$ for Planck-like data. The information comes almost entirely from $30\lesssim\ell\lesssim300$. Using the \CnB\ map only up to $\ell_{\max}=30$, $100$, $300$ and $1000$ gives $\sigma(r)=0.050$, $0.031$, $0.018$ and $0.017$. At $\ell\lesssim20$ the scalar and tensor parts have the same \CnB-to-CMB ratio ($\simeq1$), so no combination of the two maps can isolate the tensors. At $\ell\sim50$--$200$ the scalar correlation drops to $\rho^{\nu T}_{(s)}\simeq0.6$, while the tensor one stays close to unity ($\rho^{\nu T}_{(t)}=0.99$ at $\ell=51$, $0.88$ at $\ell=159$). Meanwhile the tensor \CnB-to-CMB amplitude ratio grows from $1.2$ to $9$, whereas the scalar ratio stays at $\simeq0.8$. A combination $\Theta^\nu-a_\ell\Theta^T$ then removes part of the scalar sample variance while preserving the tensor signal. Above $\ell\sim500$ both correlations vanish, as the primary CMB is damped and its acoustic oscillations average out against the smooth \CnB. The CMB therefore cannot act as a tracer of the scalar modes that dominate the \CnB\ plateau. This is why the cross-correlation does not lift the saturation discussed above. Since the \CnB\ is unpolarised, parity forces $C_\ell^{\nu B}=0$, and the $\nu E$ tensor cross-spectrum is negligible. Combining the \CnB\ with a $B$-mode experiment therefore adds essentially nothing to $r$.

\subsection{Scale-dependent spectra: running and blue tilts}

On the plateau, the tensor-to-scalar ratio of the \CnB\ spectra scales as $k^{\,n_t-(n_s-1)}$. A difference in tilt is thus the only handle that survives at high $\ell$. For slow-roll inflation, $n_t=-r/8$ is negligible, and the tilt difference, $\simeq0.035$, is already included in our $n_t=0$ forecasts. Over the enormous lever arm $2500\lesssim\ell\lesssim10^8$ ($\Delta\ln k\simeq11$), this changes the tensor-to-scalar ratio by $\sim45\%$. If the scalar running $\alpha_s$ were known exactly, a map extending to $\ell_{\max}=10^8$ would reach $\sigma(r)\simeq5\times10^{-4}$. Any uncertainty in the scale dependence of the scalar spectrum, however, mimics this effect: a prior $\sigma(\alpha_s)=10^{-4}$, ten times better than any foreseeable measurement, already brings $\sigma(r)$ back to $0.014$. Slow roll predicts $\alpha_s={\cal O}[(n_s-1)^2]$ only up to third-order slow-roll parameters, so a precision of $10^{-4}$ is not available.

The situation changes qualitatively for blue tensor spectra, $n_t>0$, predicted for instance by some models with axion gauge fields or by non-inflationary scenarios. The tensor contribution then grows relative to the scalar plateau as $\ell^{\,n_t+0.035}$, and its shape can no longer be absorbed into the scalar amplitude. Table~\ref{tab:ntblue} shows the result. For $n_t\gtrsim0.2$ and $\ell_{\max}\gtrsim10^6$, the \CnB\ reaches $\sigma(r)\lesssim5\times10^{-3}$. For $n_t=0.4$ it reaches $2\times10^{-4}$, i.e.\ $B$-mode sensitivity, and it measures $n_t$ to $\sigma(n_t)\simeq0.06$--$0.15$ for $r=0.01$. In this regime the \CnB\ is effectively measuring the primordial gravitational-wave spectrum at $k\sim10$--$10^3$~Mpc$^{-1}$ (frequencies $10^{-14}$--$10^{-12}$~Hz), between the CMB and pulsar timing arrays. Such blue spectra are, however, bounded by the gravitational-wave contribution to $\neff$ and by LIGO--Virgo--KAGRA, which allow at most $n_t\lesssim0.4$--$0.5$ for $r\sim0.01$ (e.g.\ $n_t<0.52$ at 95\% C.L. from Planck and LIGO--Virgo~\cite{Planck:2018jri}), depending on the high-frequency cutoff and on the reheating history. They also require resolving the \CnB\ at arcsecond scales and modelling its transfer functions to $\ell\sim10^6$--$10^8$. Over that range the modes enter the horizon close to neutrino decoupling and $e^\pm$ annihilation, and the plateau is no longer self-similar.

\begin{table*}
\caption{Forecast $\sigma(r)$ (CMB-CV $+$ \CnB, marginalised over $\Lambda$CDM$+\neff$, Gaussian prior $\sigma(\alpha_s)=10^{-3}$ on the scalar running) for blue tensor tilts, as a function of the maximum multipole of the \CnB\ map. Fiducial $r=0$ with $n_t$ fixed. The last two columns give $\sigma(n_t)$ for fiducial $r=0.01$ when $r$ and $n_t$ are both free. Beyond $\ell=2500$ the spectra are extrapolated on their radiation-era plateaus.}
\label{tab:ntblue}
\begin{ruledtabular}
\begin{tabular}{lccccccc}
 & \multicolumn{5}{c}{$\sigma(r)$, $n_t$ fixed} & \multicolumn{2}{c}{$\sigma(n_t)$, $r=0.01$}\\
$n_t$ & $\ell\le2500$ & $\le10^4$ & $\le10^5$ & $\le10^6$ & $\le10^8$ & $\le10^6$ & $\le10^8$\\
\hline
0.0 & 0.017 & 0.017 & 0.015 & 0.015 & 0.014 & 1.5 & 0.039\\
0.1 & 0.02 & 0.019 & 0.018 & 0.017 & $2.2\times10^{-4}$ & 0.16 & 0.037\\
0.2 & 0.022 & 0.021 & 0.021 & 0.0047 & $1.5\times10^{-5}$ & 0.1 & 0.0038\\
0.3 & 0.025 & 0.022 & 0.018 & $9.2\times10^{-4}$ & $1.9\times10^{-6}$ & 0.13 & $5.2\times10^{-4}$\\
0.4 & 0.027 & 0.022 & 0.0071 & $2.3\times10^{-4}$ & $3.1\times10^{-7}$ & 0.07 & $9.3\times10^{-5}$\\
\end{tabular}
\end{ruledtabular}
\end{table*}

\subsection{External data: BAO, clustering and the optical depth}

Could low-redshift probes reduce $\sigma(r)$ from temperature and \CnB\ maps? The correlation coefficients of $r$ with the other parameters in the CMB-CV$+$\CnB\ Fisher matrix are $0.00$ ($\omega_b$), $-0.03$ ($\omega_c$), $0.19$ ($h$), $-0.69$ ($\ln10^{10}A_s$), $0.39$ ($n_s$), $0.13$ ($\neff$) and $-0.70$ ($\tau_{\rm reio}$). The tensor signal is therefore degenerate with the primordial amplitude and, through $A_se^{-2\tau_{\rm reio}}$, with the optical depth, not with the background parameters. Baryon acoustic oscillations, which constrain $h$ and $\omega_m$, are of no help: a DESI-like prior, $\sigma(h)=0.004$ and $\sigma(\omega_c)=0.001$, changes $\sigma(r)$ from $0.0172$ to $0.0171$, and even a prior four times tighter gives $0.0169$. Galaxy clustering and weak lensing constrain the amplitude of fluctuations, but through $\sigma_8$, i.e.\ $A_s$ times the growth. After marginalising over $\omega_m$, neutrino masses, bias and non-linear modelling, Stage-IV surveys reach at best $\sigma(\ln A_s)\sim0.01$--$0.02$. A prior $\sigma(\ln A_s)=0.01$ leaves $\sigma(r)$ unchanged, while $0.003$ would improve it by $10\%$. Even perfect knowledge of $A_s$ only gives $\sigma(r)=0.012$. Perfect knowledge of $\tau_{\rm reio}$ would also give $\sigma(r)\simeq0.012$. An independent prior is, however, useful only if it is much tighter than the joint CMB$+$\CnB\ constraint itself ($\sigma_{\tau_{\rm reio}}\simeq0.001$): for a Gaussian prior of width $s$, $\sigma_r^2\to\sigma_r^2[1-\rho_{r\tau_{\rm reio}}^2\sigma_{\tau_{\rm reio}}^2/(\sigma_{\tau_{\rm reio}}^2+s^2)]$, so $s=0.002$, e.g.\ from 21-cm observations, gives only $\sigma(r)=0.0164$, and $s\simeq4\times10^{-4}$ would be needed to reach $0.013$. Large-scale $E$ modes are already included in our CMB-CV configuration and cannot be counted again. Finally, none of these probes reaches the wavenumbers $k\sim10$--$10^3$~Mpc$^{-1}$ that set the normalisation of the scalar \CnB\ plateau, so the high-$\ell$ saturation is unaffected.

\subsection{Comparison with $B$ modes}

Since $C_\ell^{\nu B}=0$ by parity (for a parity-invariant ensemble), and the $B$-mode spectrum is independent of the other parameters for fiducial $r=0$, adding $B$ modes only adds to the $rr$ element of the Fisher matrix. We compute it treating the lensing $B$ modes as a fixed Gaussian noise term, i.e.\ neglecting their dependence on $C_\ell^{EE}$ and $C_L^{\phi\phi}$ and their non-Gaussian covariance~\cite{Smith:2006nk}. The results are: $\sigma(r)=6\times10^{-5}$ for a cosmic-variance-limited, undelensed full-sky experiment; $6\times10^{-6}$ with $90\%$ delensing; $9\times10^{-5}$ for an idealised LiteBIRD-like configuration (2.2~$\mu$K-arcmin, $30'$, $f_{\rm sky}=0.7$, no foregrounds); and $6\times10^{-4}$ for an idealised ground-based configuration (1~$\mu$K-arcmin, $3'$, $f_{\rm sky}=0.03$, $70\%$ delensing, $\ell\ge30$). In all cases adding the \CnB\ leaves $\sigma(r)$ unchanged to the quoted precision: for the amplitude of a nearly scale-invariant tensor spectrum, the \CnB\ is not complementary to $B$ modes. It becomes complementary only once $r\neq0$ has been detected. $B$ modes fix the tensor amplitude at $k\sim10^{-2}$~Mpc$^{-1}$, and a high-$\ell$ \CnB\ map would measure it at $k\sim10$--$10^3$~Mpc$^{-1}$. The resulting five-to-six-decade lever arm in $k$ would constrain $n_t$, to $\sigma(n_t)\simeq0.07$--$0.13$ for $\ell_{\max}=10^6$ and below $10^{-2}$ only for $\ell_{\max}=10^8$ (Table~\ref{tab:ntblue}, which uses CMB$+$\CnB\ without $B$ modes; a joint calculation with $B$ modes would be needed to quantify the full lever arm).

\subsection{Massive eigenstates}

For massive neutrinos the tensor source in the Boltzmann equation enters as $-\frac12\dot h_{ij}n^in^j\,d\ln f_0/d\ln q$, exactly like the $\dot\phi$ term. Unlike the scalar $\psi$ term, it is not amplified by $\epsilon^2/q^2$. Moreover, gravitational waves have essentially decayed by the time the eigenstates become non-relativistic. The tensor spectrum of each eigenstate, obtained by replacing $\tau_0-\tau$ with $D_q(\tau)$ in the tensor line-of-sight integral, is therefore close to the massless one: $\ell(\ell+1)C_\ell^{(t)}\simeq(1.4$--$2)\times10^{-10}\,r$ for $\ell=12$--$40$, slightly enhanced at $\ell=2$ because the closer last-scattering surface projects larger wavenumbers. The scalar spectra, however, are amplified by $10^4$--$10^6$. The tensor-to-scalar ratio per unit $r$ drops from $\simeq0.5$ for massless neutrinos to $3\times10^{-5}$--$8\times10^{-3}$ for $\nu_1$, $2\times10^{-5}$--$5\times10^{-3}$ for $\nu_2$ and $7\times10^{-7}$--$9\times10^{-4}$ for $\nu_3$ at $2\le\ell\le40$ (NO, $m_{\rm light}=10$~meV). Within the linear multipoles ($\ell\le\ell_{\rm lin}$), the massive maps are useless for tensors, with $\sigma(r)\sim10^2$--$10^3$. At higher $\ell$ the scalar spectra return to their primordial plateau, but there non-linear clustering adds unmodelled scalar power. Maps of different eigenstates project the same gravitons onto different multipoles ($\ell\sim kD_q$), but the scalar plateau shifts in the same way, so the degeneracy is not broken. Only a lightest eigenstate that is still essentially massless, $m_{\rm light}\lesssim0.3$~meV by analogy with the scalar case (Table~\ref{tab:nidmass}), carries useful tensor information. For $m=1$~meV the mean momentum $\langle p\rangle=3.15\,T_{\nu0}=0.53$~meV gives $v\simeq0.47c$ today, and the scalar quadrupole is already amplified twelvefold.

\subsection{What the tensor \CnB\ does measure}

The \CnB\ tensor spectrum nonetheless contains information that the CMB lacks. It probes the primordial tensor spectrum from $k\sim10^{-4}$ up to $k\gtrsim1$~Mpc$^{-1}$, where it is sensitive to blue-tilted spectra or to features that would leave the CMB untouched. It also responds to stochastic gravitational-wave backgrounds of non-inflationary origin produced before recombination. The tensor modes that dominate the \CnB\ plateau entered the horizon during radiation domination, when the anisotropic stress of the very same neutrinos damps their amplitude by $\simeq20\%$~\cite{Weinberg:2003ur}. The \CnB\ would therefore measure this damping directly. All these signals, however, suffer from the same degeneracy with the scalar plateau, unless they have a distinctive scale dependence.

\section{Discussion and conclusions}
\label{sec:conclusions}

We have asked what an ideal, cosmic-variance-limited measurement of the \CnB\ anisotropies could teach us. We computed the angular spectra of the massless and massive \CnB, together with their full cross-correlation with the CMB, and forecast the constraints on cosmological parameters. Our main findings are the following.

\begin{enumerate}
\item \emph{Experimental status.} No technique currently envisaged can measure \CnB\ anisotropies beyond the dipole. Even assuming perfect angular reconstruction, a cosmic-variance-limited map of the massless \CnB\ requires $\gtrsim10^{10}$--$10^{16}$ captured neutrinos, against a few per year per 100~g of tritium. The amplified large-scale anisotropies of massive neutrinos lower the requirement for the quadrupole of the heaviest eigenstate to $\sim3\times10^3$ captures of that state, still $10^3$--$10^4$ PTOLEMY-years depending on the ordering. The forecasts presented here are therefore bounds on the information content of the \CnB, not projections for an experiment.

\item \emph{Massless \CnB: a CMB without acoustic physics.} These results apply to an eigenstate that is still relativistic today ($m\lesssim0.1$--$0.3$~meV). The spectrum is a SW plateau followed by a monotonic rise due to the radiation-era ISW. With no standard ruler, the \CnB\ alone constrains cosmology poorly, measuring mostly the epoch of equality. It is, however, highly correlated with the CMB temperature at $\ell\lesssim400$ and is insensitive to reionization. Analysed jointly with the CMB, it reduces the errors on $A_s$, $n_s$, $\tau_{\rm reio}$, $H_0$ and $\neff$ by factors 2--3 relative to Planck-like data and 1.5--2 relative to a cosmic-variance-limited CMB, through degeneracy breaking and sample-variance cancellation. The cross-correlation is essential: treating the two backgrounds as independent gives worse, not better, constraints.

\item \emph{Early dark energy.} EDE leaves a smooth, few-per-cent excess in the \CnB\ spectrum at $\ell\sim100$--$300$, through the enhanced decay of the potentials around $z_c$. The \CnB\ alone cannot detect $\fede=0.1$, but combined with a Planck-like CMB it halves $\sigma(\fede)$ and reduces $\sigma(H_0)$ by a factor $2.6$, while providing a test of EDE that does not rely on the sound horizon.

\item \emph{The low quadrupole.} In the massless limit, the \CnB\ quadrupole is $99.7\%$ correlated with the CMB one and would test whether the low CMB quadrupole is cosmological at all. It cannot, however, distinguish a primordial cutoff from a statistical fluctuation, and the massive eigenstates probe scales too small to see such a cutoff.

\item \emph{Neutrino and BBN physics.} The anisotropies are blind to $Y_p$ and $\tau_n$. By breaking degeneracies of the CMB damping tail, however, they more than halve the error on $Y_p$ for Planck-like data at fixed $\neff$ (the gain is only $10$--$30\%$ with $\neff$ free), reaching a precision equivalent to $\sigma(\tau_n)\simeq7$~s on the neutron lifetime (standard BBN, $\neff$ fixed), comparable to the beam--bottle discrepancy. A lepton asymmetry is best probed by the capture monopole, which for Dirac neutrinos is linear in $\xi_e$. The massive maps give only $\sigma(\xi)\simeq0.4$, but because the eigenstates are resolved they keep the mass measurement robust against $\xi$. The largest gain is for neutrino density isocurvature: thanks to the opposite sign of the adiabatic and isocurvature \CnB--CMB correlations, the error on the NID fraction improves by a factor $\simeq30$ relative to Planck-like data and $12$ relative to a cosmic-variance-limited CMB, (marginalised Fisher errors), with an expected 95\% upper limit $\beta_{\rm NID}<2\times10^{-3}$ at fixed cosmology from the exact likelihood, in the massless limit. A separate low-multipole calculation for a number-density map retains comparable sensitivity at $m_1=0.3$~meV and shows a sharp loss by $m_1=1$~meV. A pure, compensated lepton-number fluctuation is instead invisible to gravity and would require a capture map of Dirac neutrinos.

\item \emph{Tensor modes.} The \CnB\ collects the ISW of all gravitons that entered the horizon after $z\sim10^{10}$, so its tensor spectrum has a plateau to very high $\ell$. Combined with the CMB it improves $\sigma(r)$ from temperature and $E$ modes by a factor 3.4, to $\sigma(r)\simeq0.017$. In our high-multipole extrapolation with $n_t=0$ and a free scalar running, however, the marginalised error only approaches $\sigma(r)\simeq0.015$, because on the plateau the tensor signal is degenerate with the scalar amplitude. For slow-roll spectra the \CnB\ is not an alternative to $B$ modes, which dominate any combination, and massive eigenstates carry no useful tensor information. Strongly blue spectra ($n_t\gtrsim0.3$) are the exception: there, arcsecond-scale maps would reach $\sigma(r)\sim10^{-4}$--$10^{-3}$ and measure the tensor spectrum at $k\sim10$--$10^3$~Mpc$^{-1}$.

\item \emph{Massive \CnB: a calorimeter for the neutrino masses.} The anisotropies of slow eigenstates are amplified by up to six orders of magnitude in power and decorrelate from the CMB. Their amplitude depends steeply on the mass. Within linear theory, and for a fiducial $m_{\rm light}=10$~meV, three eigenstate maps with resolved capture lines measure the lightest mass with a precision of $\sim0.1$--$0.2$~meV; with a single unresolved map this degrades to $0.9$~meV (normal ordering) or $23$~meV (inverted). A detector resolving the lines would also measure the masses spectroscopically, from the line energies; the anisotropies provide an independent, gravity-based determination of $m_i/T_{\nu0}$ rather than the most economical one. The precision at other masses, in particular for a much lighter state whose anisotropies are far less amplified, has not been computed. With resolved lines the ordering follows from the line energies; the discriminating power of the angular spectra alone remains to be quantified with a global comparison. They also break the CMB $H_0$--$m_\nu$ degeneracy, giving $\sigma(H_0)\simeq0.4$~km\,s$^{-1}$\,Mpc$^{-1}$ with Planck-like CMB data. These numbers assume the local, non-linear neutrino distribution can be modelled perfectly; in practice it is the dominant systematic.
\end{enumerate}

Several extensions are natural. Neutrino velocity isocurvature, which requires the initial dipole of the distribution to be kept in Eq.~\eqref{eq:los}, should be studied along the lines of Sec.~\ref{sec:nuphys}. Self-interacting neutrinos would suppress free streaming before $z\sim10^5$ and imprint acoustic-like features on the massless spectrum. Neutrino decays~\cite{Terzaghi:2025} and a primordial lepton asymmetry would change both the spectra and the relative normalisation of the eigenstate maps. Finally, the \CnB\ provides a test of the origin of the large-angle CMB anomalies (Sec.~\ref{sec:quadrupole}). Our forecasts show that, at least in principle, the \CnB\ sky contains information that the CMB cannot provide on its own.

We close where we started. None of this will be measured soon, and the author has no illusion of living to see it. But the \CnB\ is not a speculation: it was released one second after the Big Bang and fills the room in which this paper is being read, at about 336 particles per cm$^3$. Pauli and Einstein made predictions that waited decades, or a century, for their experiments. Writing down what the neutrino sky has to say, for whoever eventually looks at it, seems a reasonable way to spend some time in the meantime.

\begin{acknowledgments}
The author gratefully acknowledges the assistance of Artificial Intelligence in the preparation of this manuscript. To avoid any risk of ruining their careers, no PhD students were involved in this work.

\emph{AI disclosure.} The author used the large language models Claude Opus~5.5 and Claude Fable~5.2 (Anthropic) and ChatGPT Astra~6.2 (OpenAI) to assist with literature search, code development for the numerical calculations and Fisher forecasts, drafting and editing of the text, and an internal review of the manuscript. All results were checked, and all scientific choices and conclusions are the sole responsibility of the author.

We thank the developers of \textsc{class} and \textsc{AxiCLASS} for making their codes public.

\emph{Data and code availability.} The line-of-sight and Fisher codes used in this work, together with the transfer functions, fiducial models, finite-difference steps and multipole weights, will be made publicly available upon publication. The adiabatic and NID spectra of the $T$, $E$ and massless-\CnB\ fields for $2\le\ell\le100$, with their multipole weights, are provided as an ancillary file (\texttt{cl\_ad\_nid.csv}: dimensionless $C_\ell$, not $D_\ell$, for the adiabatic mode with the fiducial $A_s$ and for the NID mode per unit $\beta_{\rm NID}$).
\end{acknowledgments}

\bibliography{refs}
\end{document}